# Robust Heterogeneous Multi-Kernel Maximum Correntropy Unscented Kalman Filter for Nonlinear Control Systems under Non-Gaussian Noises

Duc Viet Nguyen, Haiquan Zhao, *Senior Member*, *IEEE*, Jinhui Hu

***Abstract*- While multi-kernel correntropy, as a powerful local similarity measure, has demonstrated superior robustness against non-Gaussian noise and outliers, existing approaches are limited by their reliance on homogeneous kernels and suboptimal treatment of free coefficients. To address this gap, this paper introduces the concept of heterogeneous multi-kernel correntropy (HMKC), which employs a mixture of two Gaussian-Versoria functions with flexible, non-zero mean values as its kernel. Building on this criterion, we propose a unified unscented Kalman filter (UKF) framework, the robust heterogeneous multi-kernel maximum correntropy UKF (R-HMKMC-UKF), designed to enhance both estimation performance and numerical stability, thereby providing reliable state estimates for state-feedback control. The framework incorporates an enhanced particle swarm optimization algorithm to calculate and select free coefficients automatically. Simultaneously, to enhance numerical stability, a critical requirement for reliable implementation, we incorporate Moore-Penrose pseudoinversion and hyperbolic QR decomposition, which effectively address ill-conditioned matrix inversions and prevent loss of positive definiteness in covariance matrices. Finally, we validate the excellent accuracy and numerical stability of the proposed R-HMKMC-UKF in two challenging applications: IEEE 30-bus power system state estimation and land vehicle navigation, under multimodal noise and severe measurement outliers.**

***Index Terms*- enhanced particle swarm optimization, unscented Kalman filter, heterogeneous multi-kernel correntropy**

## I. INTRODUCTION

THE Kalman filter (KF) plays a pivotal role in control processes by providing an optimal state estimate in the presence of measurement and process noise [1-3]. In many practical applications, particularly nonlinear systems, wireless sensor networks, and smart power grids, system states are often not directly measurable [4]. Even when measurements are available, they are typically corrupted by noise and, when transmitted over resource-constrained communication channels, may suffer from packet loss or be deliberately compressed to reduce bandwidth usage [6,7]. The KF enables accurate and stable reconstruction of these latent states from such imperfect data, thereby delivering reliable inputs for state-feedback controllers. As a result, the performance, stability, and robustness of the overall control system are maintained even under conditions of model uncertainty and limited communication resources [8]. However, in practice, systems are often nonlinear and subject to non-Gaussian noise, especially heavy-tailed distributions [9]. It is generally recognized that there are two directions to improve the estimation performance, including developing nonlinear KF variants or constructing new optimization criteria. The comparative advantages and limitations of data-driven approaches versus model-based Kalman filter frameworks have been extensively analyzed in recent literature. These studies emphasize that while deep learning excels in data-rich environments, KF-based methods remain indispensable for real-time, safety-critical applications due to their interpretability and rigorous theoretical guarantees [10-14].

Considering the first research direction, based on some approximation methods, scientists have introduced nonlinear algorithms such as unscented KF (UKF), extended KF (EKF), and cubature KF (CKF) [3,15,16]. Specifically, the EKF achieves linearization by truncating the Taylor series of the nonlinear function after the first-order term, resulting in an approximate straight-line relationship. However, this crude approximation will degrade performance when facing systems with strong nonlinearity, while UKF, based on unscented transformation (UT), can achieve better estimation [9]. In addition, iterative EKF and UKF variants have also been introduced, which use the latest estimation results in each iteration and trade off between execution speed and estimation efficiency [17]. Furthermore, numerical stability is a critical issue for UKF, where the inversion of a matrix with ill-conditioned elements or the positive definite condition of the matrix used in the Cholesky decomposition are prominent concerns [18,19]. To address this issue, square root variants, which are designed to avoid direct computation of the covariance matrix have been developed [20]. Notably, to address the failure of Cholesky decomposition of negative weight coefficients hyperbolic singular value decomposition (SVD) and hyperbolic QR are applied, thereby obtaining improved square root filters [15,18,19,21].

Considering the second research direction, the construction of new optimization criteria to replace the minimum mean square error (MSE) is an actively discussed topic among scholars. In recent years, in contrast to conventional second-order statistical methods, information-theoretic quantities such as correntropy and entropy, which are capable of capturing higher-order statistics, have been applied to estimate directly from data [22-24]. Based on these quantities, the optimality criteria minimum error entropy (MEE) and maximum correntropy criterion (MCC) have been derived, respectively, and have been widely implemented in fields such as signal processing, state estimation, and machine learning, etc., due to their superior performance [9,25]. However, the MEE

This work was supported by the National Natural Science Foundation of China (grant: 62671522, gant: 62171388, grant: 61871461, grant: 61571374).

(*Corresponding author*: *Haiquan Zhao*).

Duc Viet Nguyen (e-mail: ducvietpkkq@gmail.com), Haiquan Zhao (e-mail: hqzhao_swjtu@126.com), and Jinhui Hu (e-mail: jhhu_swjtu@126.com) are with the Key Laboratory of Magnetic Suspension Technology and Maglev Vehicle, Ministry of Education, School of Electrical Engineering, Southwest Jiaotong University Chengdu, China.

criterion, which is based on double summation operations, requires large computational time and has poorer numerical stability than MCC. Consider the correntropy, which is derived from Renyi's entropy, as a measure of local similarity. To further enhance this measure, mixture correntropy (MC) was proposed, employing a kernel formed by the weighted sum of two Gaussian kernels with distinct bandwidths [26]. However, a limitation of both correntropy and MC is that they use zero-mean kernel functions. This can lead to their ineffective performance when dealing with complex non-Gaussian noise, especially multimodal distributions. To overcome this problem, the concept of multi-kernel correntropy (MKC) was proposed, which uses flexible mean kernels at different locations [27]. However, there is still a shortcoming in all existing MKCs, which is that they only use a single kernel type [28-30]. Since each kernel type has its advantages and disadvantages, combining them will increase the processing power [28]. Specifically, the resulting kernel function based on the Gaussian-Laplace combination handles heterogeneous data more efficiently than the correntropy using a single kernel. However, the Laplace kernel, whose derivative does not exist at zero, will lead to instability, especially in gradient-based methods [30]. In contrast, the Gaussian-Cauchy or Gaussian-Student's $t$ mixture kernel has achieved excellent performance due to the heavy-tailed characteristic of the Cauchy/Student's $t$ combined with the smooth and strictly positive definite properties of the Gaussian. Unfortunately, all existing studies on the combination of two different types of kernels have fixed the mean value at zero, which leads to a decline in performance when faced with multimodal noise. Furthermore, an urgent problem in all filters based on information-theoretic quantities that have been analyzed is the influence of free coefficients, especially the kernel bandwidth [31]. In addition, the mean values of each component kernel function, which makes the difference between MKC and MC, must also be determined by some appropriate principle [32].

Considering the above analyses and existing studies, this paper proposes a unified UKF framework that is consistent in both estimation performance and numerical stability, with some proposed contributions as follows:

1) A novel similarity measure, termed heterogeneous multi-kernel correntropy (HMKC), is proposed by combining Gaussian and Versoria kernel functions with flexible mean and bandwidth values as the kernel function. The Gaussian component ensures smoothness and rapid convergence under near-Gaussian conditions, while the Versoria component, characterized by its heavy-tailed, rational-form structure, enhances robustness against impulsive outliers without incurring the computational burden of exponential evaluations. At the same time, some important properties of HMKC are analyzed.

2) Building upon the HMKC criterion, a heterogeneous multi-kernel maximum correntropy (HMKMC)-based UKF (HMKMC-UKF) is proposed.

3) An enhanced particle swarm optimization (EnPSO) algorithm is developed, integrating opposition-based learning and chaotic map sequences to enhance convergence toward the global optimum.

4) We present a unified robust HMKMC-UKF (R-HMKMC-UKF) framework that integrates two key enhancements: (i) automatic tuning of free coefficients via the EnPSO algorithm, and (ii) improved numerical stability through the joint use of Moore-Penrose pseudoinversion and hyperbolic QR decomposition, thereby mitigating issues arising from ill-conditioned matrix inversions and loss of positive definiteness in covariance estimates. At the same time, the excellent accuracy and stability compared with existing studies are validated via state estimation of the IEEE-30bus power system and a land vehicle, under complex conditions.

To provide a more visual understanding of our research, the hierarchical structure of the proposed R-HMKMC-UKF framework is illustrated in Figure 1. The rest of this paper is organized as follows: Section II introduces the concept and properties of MKMC. Sections III and IV detail the derivation of the HMKMC-UKF and R-HMKMC-UKF algorithms, respectively. Numerical simulations are discussed in Section V, with conclusions in Section VI.

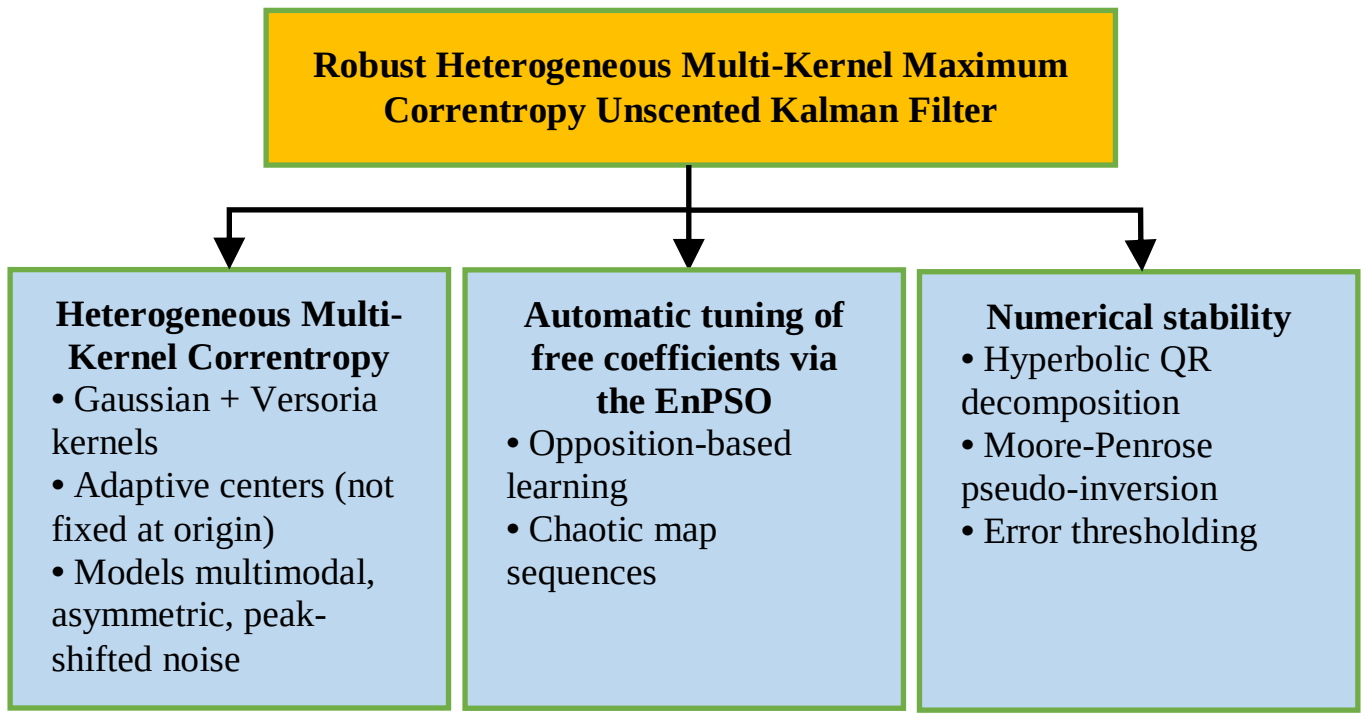

**Fig 1.** Proposed R-HMKMC-UKF framework

## II. HETEROGENEOUS MULTI-KERNEL CORRENTROPY

### *A. Definitions*

First of all, the MC criterion [9,26] is formulated as a linear combination of two Gaussian kernels possessing different bandwidths yet sharing a zero mean, and is described as:

$$M_{MC}(X,Y) = \mathbf{E}\left[\eta G_{\alpha_1}(X,Y) + (1-\eta) G_{\alpha_2}(X,Y)\right] \tag{1}$$

where $X$ and $Y$ represent random variables; $\mathbf{E}[.]$ denotes the expectation operator; $\eta$ denotes the mixture coefficient $(0 \leq \eta \leq 1)$; $\alpha_1$ and $\alpha_2$ stand for the bandwidths of Gaussian kernel functions $G_{\alpha_1}$ and $G_{\alpha_2}$, respectively.

To solve the MC problem using only zero-mean kernels and enhance the measurability, the MKC criterion, which employs Gaussian kernels with different bandwidths and non-zero mean, is described as follows:

$$M_{MKC}(X,Y) = \mathbf{E}\left[\eta G_{\alpha_1}(e-d_1) + (1-\eta) G_{\alpha_2}(e-d_2)\right] \tag{2}$$

where $d_1$ and $d_2$ are the center values; $e = X - Y$ represents the error variable.

**Remark 1**: It can be easily observed that MKC will become MC when $d_1 = d_2 = 0$.

To further enhance the similarity measurement capability while overcoming the defect of each single kernel type, the concept of HMKC, in which the kernel function is a Gaussian-Versoria mixture, is defined as follows:

$$M_{HMKC}\left(X,Y\right) = \mathbf{E}\left[\eta G_\alpha\left(e-d_1\right)+\left(1-\eta\right)V_\beta\left(e-d_2\right)\right] \tag{3}$$

with

$$G_\alpha\left(e-d_1\right) = \exp\left[-\left(e-d_1\right)^2/\left(2\alpha^2\right)\right] \tag{4}$$

$$V_\beta\left(e-d_2\right) = \left(8\beta^3\right)\Big/\left[4\beta^2+\left(e-d_2\right)^2\right] \tag{5}$$

where $V_\beta$ represents a Versoria kernel with bandwidth $\beta$ [33].

**Remark 2:** While Versoria and Student’s *t* (ν=1, Cauchy) share a second-order algebraic tail decay ( $O\left(e^{-2}\right)$ ), their heterogeneous Gaussian mixture offers critical quantitative advantages beyond form-factor simplification: Computational Profiling: Versoria uses only basic arithmetic, avoiding the expensive Gamma and exponential functions of Student’s t/Cauchy, reducing evaluation overhead by $\sim 80-90\%$ . Numerical Stability: Under extreme outliers (e.g., $e = 100$ ), the Gaussian component underflows to zero ( $\exp\left(-5000\right) \approx 0$ ), causing complete information loss. In contrast, the rational Versoria form ( $8/\left(4+100^2\right) \approx 7.99\times 10^{-4}$ ) retains a valid, non-zero weight. Thus, this combination ensures rapid convergence for small errors while guaranteeing bounded influence and strict numerical stability for extreme outliers, avoiding the underflow and computational burdens of standard heavy-tailed mixtures.

The flexibility and robustness of the HMKC distribution are analyzed by discussing the empirical influence function (EIF) and probability density function (PDF) of the HMKC distribution. Specifically, Figure 2 compares the PDFs of several kernel configurations, Gaussian, Versoria, and their HMKC, under identical bandwidth settings. The Gaussian kernel exhibits a sharp, light-tailed peak, reflecting high sensitivity to small errors but poor tolerance to outliers. In contrast, the Versoria kernel displays significantly heavier tails, enabling robustness against impulsive disturbances at the cost of reduced precision under near-Gaussian conditions. The HMKC PDF interpolates smoothly between these two extremes, offering a balanced trade-off: it retains sufficient concentration around zero for efficient estimation under nominal noise, while maintaining heavy enough tails to accommodate large deviations. This balance is further validated by the EIF shown in Figure 3. The EIF quantifies the sensitivity of an estimator to individual error samples and directly reflects its robustness. As expected, the Gaussian EIF grows linearly with error magnitude before saturating slowly, making it vulnerable to outliers. The Versoria EIF, on the other hand, saturates rapidly, assigning bounded influence to large errors, a hallmark of robust estimators. Crucially, the HMKC EIF inherits the best of both worlds: For small errors ( $\left|e\right| \leq 1$ ), it closely follows the Gaussian EIF, ensuring high statistical efficiency and fast convergence; For large errors ( $\left|e\right| \geq 1$ ), it asymptotically approaches the Versoria EIF, effectively suppressing the impact of outliers through bounded influence.

Moreover, the introduction of non-zero, flexible centers ( $d_1 \neq 0$ and $d_2 \neq 0$ )endows HMKC with the ability to model asymmetric or multimodal error distributions, a common scenario in real-world systems affected by sensor biases, calibration drift, or transient faults. As illustrated in Figures 2 and 3, shifting the kernel centers induces a bimodal PDF and an asymmetric EIF, allowing the criterion to simultaneously capture structured measurement biases (e.g., ±2 peak shifts) and heavy-tailed anomalies. This dual capability is particularly advantageous in applications such as power system state estimation or underwater cooperative localization, where sensor faults coexist with impulsive acoustic interference.

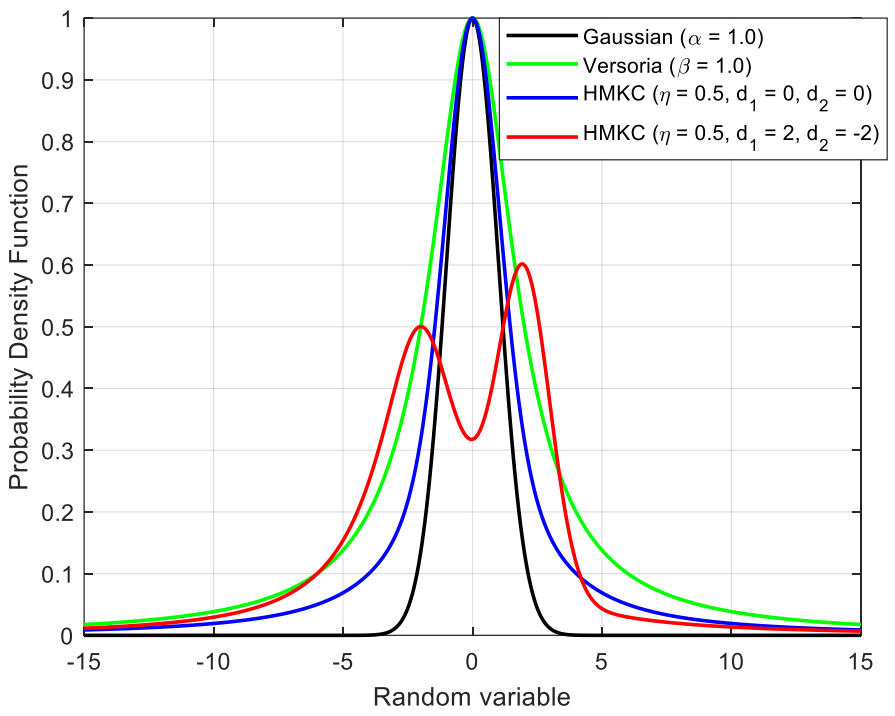

**Fig 2.** PDFs of different distributions

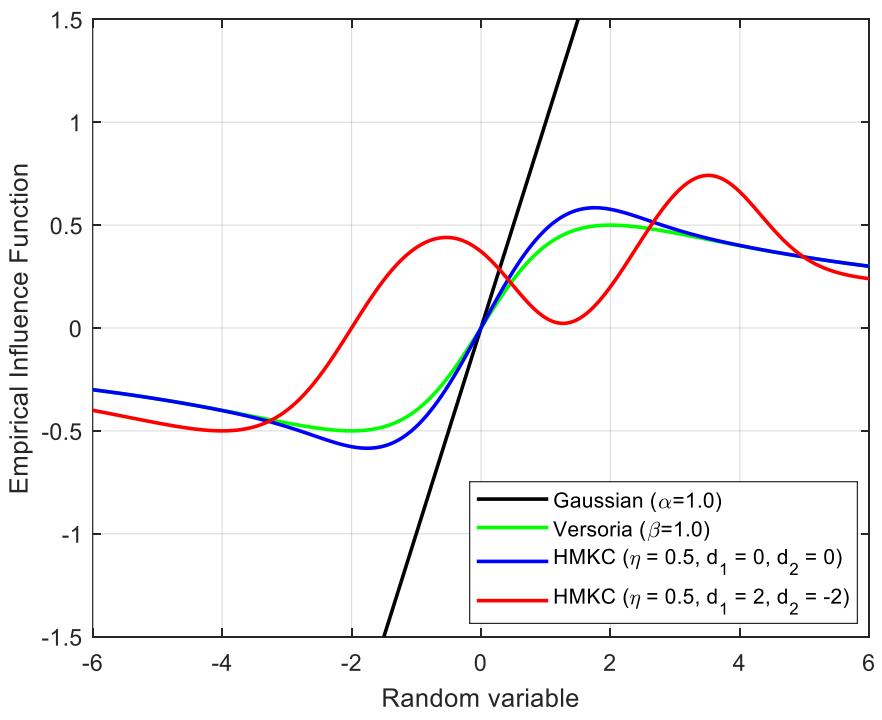

**Fig 3.** EIFs of the different distributions

**Remark 3:** If $\eta = 0$ then HMKC is simplified to a Versoria kernel with non-zero mean, otherwise if $\eta = 1$ then HMKC is simplified to a Gaussian kernel with non-zero mean. In addition, the shape of HMKC is directly affected by coefficients including $\alpha, \beta$ bandwidths; $d_1, d_2$ center values, therefore, a mechanism is needed to determine these coefficients. These properties are illustrated in Figure 4-(a,b,c).

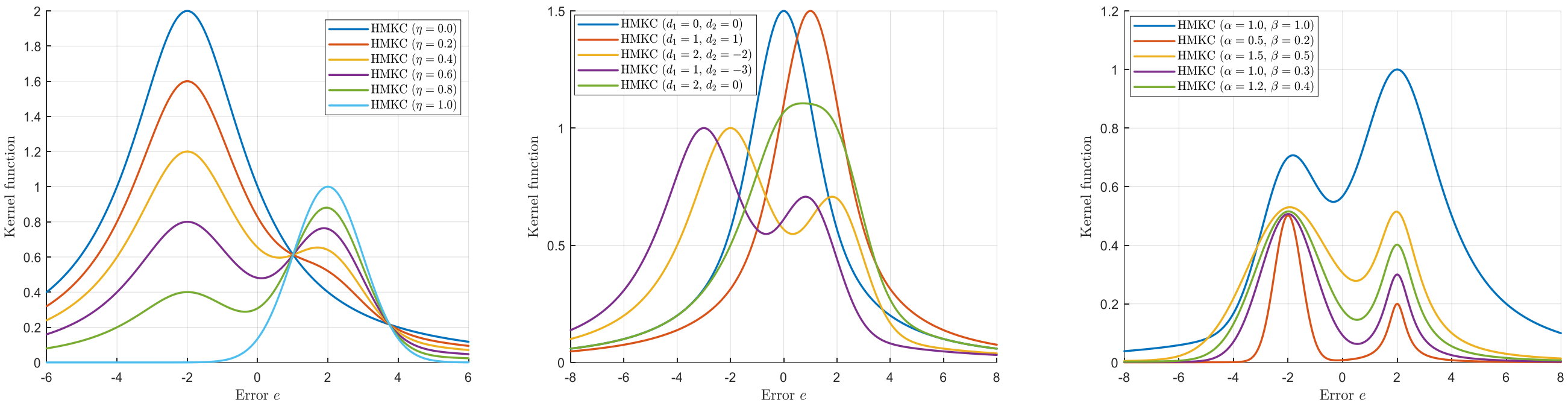

(a) (b) (c)

**Fig 4.** The influence of free coefficients: (a)- mixture coefficient; (b)- center coefficients; (c)- kernel bandwidths

### ***B. Properties***

In this subsection, some important properties of HMKC are provided and analyzed as follows:

**Property 1:** Unlike conventional zero-mean correntropy, $M_{HMKC}(X,Y) \neq M_{HMKC}(Y,X)$, in general, due to the potentially distinct centers $d_1 \neq d_2$. However, the kernel is symmetric about its respective centers. This enables the modeling of asymmetric, skewed, or multimodal error distributions by placing $d_1$ and $d_2$ near the modes of the probability density function (PDF) $\rho_e(.)$.

**Property 2:** For all $e \in \mathbb{R}$, consequently: $0 < M_{HMKC}(X,Y) \leq 1$, with equality $M_{HMKC}(X,Y) = 1$ if and only if $X = Y$ almost surely.

***Proof***: Proof of positivity: It can be seen that

$$G_\alpha(e-d_1) = \exp\left[-(e-d_1)^2 / (2\alpha^2)\right] > 0 \tag{6}$$

$$V_\beta(e-d_2) = 8\beta^3 \Big/ \left[4\beta^2 + (e-d_2)^2\right] > 0 \tag{7}$$

on the other hand $0 \leq \eta \leq 1$ therefore $V_{HMKC}(X,Y) > 0$.

Proof of bounded: It can be seen that $G_\alpha(e-d_1) = \exp\left[-(e-d_1)^2 / (2\alpha^2)\right] \leq \exp(0) = 1$ and $V_\beta(e-d_2) = 8\beta^3 \Big/ \left[4\beta^2 + (e-d_2)^2\right] \leq \frac{1}{1} = 1$, on the other hand $0 \leq \eta \leq 1$ therefore $M_{HMKC}(X,Y) \leq \eta * 1 + (1-\eta) * 1 = 1$.

Combining the two proof steps above gives: $0 < M_{HMKC}(X,Y) \leq 1$. This completes the proof.

**Property 3:** Let $\rho_e(.)$ denote the PDF of the error variable *e*. Then, in the limit as the kernel bandwidth parameters vanish, the HMKC converges to a weighted sum of the error PDF evaluated at the kernel centers:

$$\lim_{\{\alpha,\beta\} \to 0^+} M_{HMKC}(X,Y) = \sqrt{2\pi}\alpha\rho_e(d_1) + 2\pi\beta\rho_e(d_2) \tag{8}$$

***Proof***: when $\alpha \to 0^+$, the Gaussian kernel function $G_\alpha(e-d_1)$ approach the Dirac delta function $\zeta(.)$, obtains: $G_\alpha(e-d_1) \to \sqrt{2\pi}\alpha\zeta(e-d_1)$. Similarly, the Versoria kernel function is also obtained: $V_\beta(e-d_2) \to 2\pi\beta\zeta(e-d_2)$. Then the following representation is obtained:

$$\begin{aligned}
&\lim_{\{\alpha,\beta\} \to 0^+} M_{HMKC}(X,Y) = \\
&\quad = \lim_{\{\alpha,\beta\} \to 0^+} \mathbf{E}\left[\eta G_\alpha(e-d_1) + (1-\eta)V_\beta(e-d_2)\right] \\
&\quad = \eta\sqrt{2\pi}\alpha\rho_e(d_1) + (1-\eta)2\pi\beta\rho_e(d_2)
\end{aligned} \tag{9}$$

This completes the proof.

**Property 4:** When the kernel bandwidth parameters $\alpha$ an $\beta$ are sufficiently large, i.e., when the error *e* is small relative to both $\alpha$ and $\beta$ the Gaussian-Versoria heterogeneous mixture kernel admits the following second-order Taylor approximation:

$$M_{HMKC}(X,Y) \approx 1 - \left(\frac{\eta(e-d_1)^2}{2\alpha^2} + \frac{(1-\eta)(e-d_2)^2}{4\beta^2}\right) \tag{10}$$

Consequently, maximizing the sample-based Gaussian-Versoria mixture correntropy is asymptotically equivalent to minimizing a weighted sum of squared deviations about the non-zero centers $d_1$ and $d_2$. In the special case where $d_1 = d_2 = 0$, this reduces to a scaled MSE, thereby ensuring consistency with classical Kalman filtering under Gaussian noise assumptions.

***Proof***: When x is small enough, apply the approximation $\exp(x) \approx 1 + x$ to the Gaussian kernel to get: $G_\alpha(e-d_1) \approx 1 - (e-d_1)^2 / (2\alpha^2)$, continue applying the approximation to the Versoria kernel to get: $V_\beta(e-d_2) \approx 1 - (e-d_2)^2 / (4\beta^2)$, receive:

$$\begin{aligned}
&M_{HMKC}(X,Y) = \eta G_\alpha(e-d_1) + (1-\eta)C_\beta(e-d_2) \\
&\quad \approx \eta\left[1 - (e-d_1)^2 \big/ (2\alpha^2)\right] + (1-\eta)\left[1 - (e-d_2)^2 \big/ (4\beta^2)\right] \\
&\quad = 1 - \left(\eta(e-d_1)^2 \big/ (2\alpha^2) + (1-\eta)(e-d_2)^2 \big/ (4\beta^2)\right)
\end{aligned} \tag{11}$$

If $d_1 = d_2 = 0$ then $M_{HMKC}(X,Y) \approx 1 - \left[\frac{\eta}{2\alpha^2} + \frac{(1-\eta)}{4\beta^2}\right] \cdot MSE$ which confirms that the proposed criterion recovers the classical MSE objective in the limit of small errors and zero-centered kernels, ensuring compatibility with standard Kalman theory under nominal Gaussian conditions.

This completes the proof.

**Property 5:** The Gaussian component of the kernel decays exponentially as $|e| \to \infty$ , while the Versoria component decays algebraically as $1/e^2$ . Consequently, the Versoria tail is significantly heavier than that of the Gaussian, rendering the heterogeneous mixture robust to large outliers. This hybrid structure enables the filter to exploit the smoothness and rapid convergence of the Gaussian kernel for small to moderate errors, while leveraging the heavy-tailed nature of the Versoria kernel to suppress the influence of extreme outliers.

## III. DERIVATION OF THE HMKMC-UKF ALGORITHM

This section provides a detailed derivation of the HMKMC-UKF algorithm, including all key computational steps.

Consider the discrete-time state and measurement systems defined as:

$$\mathbf{x}_t = \mathbf{f}\left(\mathbf{x}_{t-1}\right) + \mathbf{q}_t \tag{12}$$

$$\mathbf{y}_t = \mathbf{g}\left(\mathbf{x}_t\right) + \mathbf{r}_t \tag{13}$$

where $\mathbf{x}_t \in \mathbb{R}^n$ and $\mathbf{y}_t \in \mathbb{R}^m$ stands for the state and measurement vector; $\mathbf{f}(.)$ is the state transition function; $\mathbf{g}(.)$ is the measurement function; $\mathbf{q}_t$ and $\mathbf{r}_t$ stand for process noise and measurement noise, with covariance matrices $\mathbf{Q}_t \in \mathbb{R}^{n \times n}$ and $\mathbf{R}_t \in \mathbb{R}^{m \times m}$ , respectively.

***State prediction***: Performing unscented transformation (UT) on $\hat{\mathbf{x}}_{t-1|t-1}$ yields $2n+1$ sigma points (SPs):

$$\phi_{t-1|t-1}^{\ell} = \begin{cases} \hat{\mathbf{x}}_{t-1|t-1} & ; \ell = 0 \\ \hat{\mathbf{x}}_{t-1|t-1} + \left(\sqrt{(n+\tau)\mathbf{P}_{t-1|t-1}}\right)_{\ell} & ; \ell = 1, 2, .., n \\ \hat{\mathbf{x}}_{t-1|t-1} - \left(\sqrt{(n+\tau)\mathbf{P}_{t-1|t-1}}\right)_{\ell-n} & ; \ell = n+1, .., 2n \end{cases} \tag{14}$$

$$\tau = \kappa^2 (n + \xi) - n \tag{15}$$

where $\left(\sqrt{(n+\tau)\mathbf{P}_{t-1|t-1}}\right)_{\ell}$ stands for the $\ell^{th}$ column of the matrix $\sqrt{(n+\tau)\mathbf{P}_{t-1|t-1}}$ ; $\kappa$ is the distribution coefficient of SPs, and $\xi$ is the scale coefficient.

Subsequently, the prior state estimation $\hat{\mathbf{x}}_{t|t-1}$ and the prior state error covariance matrix $\mathbf{P}_{t|t-1}$ are calculated according to:

$$\hat{\mathbf{x}}_{t|t-1} = \sum_{\ell=0}^{2n} \psi_b^{\ell} \mathbf{f}\left(\phi_{t-1|t-1}^{\ell}\right) \tag{16}$$

$$\mathbf{P}_{t|t-1} = \sum_{\ell=0}^{2n} \psi_c^{\ell} \left(\mathbf{f}\left(\phi_{t-1|t-1}^{\ell}\right) - \hat{\mathbf{x}}_{t|t-1}\right)\left(\mathbf{f}\left(\phi_{t-1|t-1}^{\ell}\right) - \hat{\mathbf{x}}_{t|t-1}\right)^T + \mathbf{Q}_{t-1} \tag{17}$$

where $\psi_c^{\ell} = \tau / (n+\tau) + \left(1 - \kappa^2 + \omega\right)$ represents the variance weight of SPs; $\psi_b^{\ell} = \tau / (n+\tau)$ is the mean weight of SPs.

***Measurement Update*:** Similarly, continue to perform UT on $\hat{\mathbf{x}}_{t|t-1}$ and $\mathbf{P}_{t|t-1}$ to get *2n+1* SPs as follows:

$$\phi_{t|t-1}^{\ell} = \begin{cases} \hat{\mathbf{x}}_{t|t-1} & ; \ell = 0 \\ \hat{\mathbf{x}}_{t|t-1} + \left(\sqrt{(n+\tau)\mathbf{P}_{t|t-1}}\right)_{\ell} & ; \ell = 1, 2, .., n \\ \hat{\mathbf{x}}_{t|t-1} - \left(\sqrt{(n+\tau)\mathbf{P}_{t|t-1}}\right)_{\ell-n} & ; \ell = n+1, .., 2n \end{cases} \tag{18}$$

Subsequently, the cross-covariance matrix $\mathbf{P}_{xy,t}$ between the state and measurement, along with the predicted measurement mean $\hat{\mathbf{y}}_{t|t-1}$ , are calculated as:

$$\hat{\mathbf{y}}_{t|t-1} = \sum_{\ell=0}^{2n} \psi_b^{\ell} \mathbf{g}_i(\phi_{t|t-1}^{\ell}) \tag{19}$$

$$\mathbf{P}_{xy,t} = \sum_{\ell=0}^{2n} \psi_c^{\ell} \left(\phi_{t|t-1}^{\ell} - \hat{\mathbf{x}}_{t|t-1}\right)\left(\mathbf{g}_i(\phi_{t|t-1}^{\ell}) - \hat{\mathbf{y}}_{t|t-1}\right)^T \tag{20}$$

To complete the measurement update, a dual noise model incorporating both process and measurement uncertainties is applied [15,27]. The measurement slope matrix is defined as:

$$\tilde{\mathbf{B}}_t = \left(\mathbf{P}_{t|t-1}^{-1} \mathbf{P}_{xy,t}\right)^T \tag{21}$$

Then, the measurement function (13) can be approximated by:

$$\mathbf{y}_t \approx \hat{\mathbf{y}}_{t|t-1} + \tilde{\mathbf{B}}_t \left(\mathbf{x}_t - \hat{\mathbf{x}}_{t|t-1}\right) + \mathbf{r}_t \tag{22}$$

Let the prior state estimation error $\boldsymbol{\omega}_t = \mathbf{x}_t - \hat{\mathbf{x}}_{t|t-1}$ , Eq.(22) can be rewritten as:

$$\begin{bmatrix} \hat{\mathbf{x}}_{t|t-1} \\ \mathbf{y}_t - \hat{\mathbf{y}}_{t|t-1} + \tilde{\mathbf{B}}_t \hat{\mathbf{x}}_{t|t-1} \end{bmatrix} = \begin{bmatrix} \mathbf{I} \\ \tilde{\mathbf{B}}_t \end{bmatrix} \mathbf{x}_t + \boldsymbol{\nu}_t \tag{23}$$

where $\mathbf{I}$ represents the identity matrix; $\boldsymbol{\nu}_t = \begin{bmatrix} -\boldsymbol{\omega}_t & \mathbf{r}_t \end{bmatrix}^T$ and

$$\mathrm{E}\left[\boldsymbol{\nu}_t \boldsymbol{\nu}_t^T\right] = \begin{bmatrix} \mathbf{P}_{t|t-1} & 0 \\ 0 & \mathbf{R}_t \end{bmatrix} = \begin{bmatrix} \mathbf{U}_{P,t|t-1} \mathbf{U}_{P,t|t-1}^T & 0 \\ 0 & \mathbf{U}_{R,t} \mathbf{U}_{R,t}^T \end{bmatrix} = \mathbf{U}_t \mathbf{U}_t^T \tag{24}$$

where $\mathbf{U}_{R,t} \in \mathbb{R}^{m \times m}$ and $\mathbf{U}_{P,t|t-1} \in \mathbb{R}^{n \times n}$ stand for the Cholesky decomposition factors of $\mathbf{R}_t$ and $\mathbf{P}_{t|t-1}$ , respectively.

Then multiplying $\mathbf{U}_t^{-1}$ on both sides of Eq.(23), obtaining:

$$\mathbf{W}_t = \mathbf{S}_t \mathbf{x}_t + \mathbf{e}_t \tag{25}$$

$$\mathbf{W}_t = \mathbf{U}_t^{-1} \begin{bmatrix} \hat{\mathbf{x}}_{t|t-1} \\ \mathbf{y}_t - \hat{\mathbf{y}}_{t|t-1} + \tilde{\mathbf{B}}_t \hat{\mathbf{x}}_{t|t-1} \end{bmatrix} = \left[\mathrm{w}_{1,t}, \mathrm{w}_{2,t}, ..., \mathrm{w}_{n+m,t}\right]^T \tag{26}$$

$$\mathbf{S}_t = \mathbf{U}_t^{-1} \begin{bmatrix} \mathbf{I} \\ \tilde{\mathbf{B}}_t \end{bmatrix} = \left[\mathbf{s}_{1,t}^T, ..., \mathbf{s}_{n+m,t}^T\right]^T \tag{27}$$

$$\mathbf{e}_t = \mathbf{U}_t^{-1} \begin{bmatrix} -\boldsymbol{\omega}_t \\ \mathbf{r}_t \end{bmatrix} = \left[e_{1,t}, ..., e_{n+m,t}\right]^T \tag{28}$$

Combining Eq.(3) and Eq.(28), the cost function based on HMKC is obtained as follows:

$$\begin{aligned} &J_{HMKMC}\left(\mathbf{x}_t\right) = \\ &= \frac{1}{N}\sum_{i=1}^{N}\left[\eta \exp\left[-\frac{\left(e_{i,t}-d_1\right)^2}{2\alpha^2}\right] + \frac{\left(1-\eta\right)8\beta^3}{\left[4\beta^2+\left(e_{i,t}-d_2\right)^2\right]}\right] \end{aligned} \tag{29}$$

where $e_{i,t} = \mathrm{w}_{i,t} - \mathbf{s}_{i,t}\mathbf{x}_t$ and $N = m+n$

The optimal state estimate is obtained by solving the maximization problem defined in Eq. (29):

$$\hat{\mathbf{x}}_{t|t} = \underset{\mathbf{x}_t}{\arg\max}\left(\frac{1}{N}\sum_{i=1}^{N}\left[\begin{aligned} &\eta\exp\left[-\left(e_{i,t}-d_1\right)^2 / \left(2\alpha^2\right)\right] \\ &+\left[\left(1-\eta\right)8\beta^3\right] / \left[4\beta^2+\left(e_{i,t}-d_2\right)^2\right] \end{aligned}\right]\right) \tag{30}$$

Differentiating the cost function with respect to the state and setting the result to zero leads to:

$$\frac{\partial J_{HMKMC}\left(\mathbf{x}_t\right)}{\partial \mathbf{x}_t} = \frac{1}{N}\sum_{i=1}^{N}\left[\begin{aligned} &\frac{\eta\mathbf{s}_{i,t}\left(e_{i,t}-d_1\right)}{\alpha^2}\exp\left[-\frac{\left(e_{i,t}-d_1\right)^2}{2\alpha^2}\right] \\ &+\frac{\left(1-\eta\right)\mathbf{s}_{i,t}16\beta^3\left(e_{i,t}-d_2\right)}{\left[4\beta^2+\left(e_{i,t}-d_2\right)^2\right]^2} \end{aligned}\right] = 0 \tag{31}$$

Observing Equation (31), it can be rewritten in the form:

$$\hat{\mathbf{x}}_{t|t} = \left(\sum_{i=1}^{N}\mathbf{\Delta}_{i,t}\left(e_{i,t}\right)\mathbf{s}_{i,t}^T\mathbf{s}_{i,t}\right)^{-1}\left(\sum_{i=1}^{N}\mathbf{\Delta}_{i,t}\left(e_{i,t}\right)\mathbf{s}_{i,t}^T\mathrm{w}_{i,t}\right) \tag{32}$$

$$\Delta_{i,t}\left(e_{i,t}\right) = \eta\frac{\exp\left[-\frac{\left(e_{i,t}-d_1\right)^2}{2\alpha^2}\right]}{\alpha^2} + \left(1-\eta\right)\frac{16\beta^3}{\left[4\beta^2+\left(e_{i,t}-d_2\right)^2\right]^2} \tag{33}$$

It can be observed that Eq.(32) is a non-linear fixed-point equation with variable $\mathbf{x}_t$, so it can be rewritten in matrix form:

$$\hat{\mathbf{x}}_{t|t} = \left(\mathbf{S}_t^T\mathbf{\Delta}_t\mathbf{S}_t\right)^{-1}\left(\mathbf{S}_t^T\mathbf{\Delta}_t\mathbf{W}_t\right) \tag{34}$$

where

$$\mathbf{\Delta}_t = \begin{bmatrix} \mathbf{\Delta}_{P,t} & 0 \\ 0 & \mathbf{\Delta}_{R,t} \end{bmatrix} \tag{35}$$

$$\mathbf{\Delta}_{P,t} = diag\left(\Delta_{1,t}(e_{i,t}),...,\Delta_{n,t}(e_{n,t})\right) \tag{36}$$

$$\mathbf{\Delta}_{R,t} = diag\left(\Delta_{n+1,t}(e_{n+1,t}),...,\Delta_{n+m,t}(e_{n+m,t})\right) \tag{37}$$

Employ the matrix inversion lemma, Eq.(34) can be simplified:

$$\hat{\mathbf{x}}_{t,t} = \hat{\mathbf{x}}_{t|t-1} + \tilde{\mathbf{K}}_t\left(\mathbf{y}_t - \hat{\mathbf{y}}_{t|t-1}\right) \tag{38}$$

where

$$\tilde{\mathbf{K}}_t = \tilde{\mathbf{P}}_{t|t-1}\tilde{\mathbf{B}}_t^T\left(\tilde{\mathbf{B}}_t\tilde{\mathbf{P}}_{t|t-1}\tilde{\mathbf{B}}_t^T + \tilde{\mathbf{R}}_t\right)^{-1} \tag{39}$$

$$\tilde{\mathbf{P}}_{t|t-1} = \mathbf{U}_{P,t|t-1}\mathbf{\Delta}_{P,t}^{-1}\mathbf{U}_{P,t|t-1}^T \tag{40}$$

$$\tilde{\mathbf{R}}_t = \mathbf{U}_{R,t}\mathbf{\Delta}_{R,t}^{-1}\mathbf{U}_{R,t}^T \tag{41}$$

It can be easily observed that Eq.(38) is a non-linear fixed-point equation with a variable $\mathbf{x}_t$, then applying a fixed-point iteration with a threshold $\varepsilon$ will find the estimated value.

At the final stage, the matrix $\mathbf{P}_{t|t}$ is determined by:

$$\mathbf{P}_{t|t} = \left(\mathbf{I}_{n\times n} - \tilde{\mathbf{K}}_t\tilde{\mathbf{B}}_t\right)\mathbf{P}_{t|t-1}\left(\mathbf{I}_{n\times n} - \tilde{\mathbf{K}}_t\tilde{\mathbf{B}}_t\right)^T + \tilde{\mathbf{K}}_t\mathbf{R}_t\tilde{\mathbf{K}}_t^T \tag{42}$$

A pseudocode implementation of the HMKMC-UKF algorithm is provided in **Algorithm 1**.

**Algorithm 1** HMKMC-UKF pseudocode

1: **Initialization**: $\alpha$, $\beta$, $d_1$, $d_2$, $\eta$, $\hat{\mathbf{x}}_{0|0}$, $\mathbf{P}_{0|0}$, $\varepsilon$

2: **for** *t* = 1,2,... **do**

3: Calculate: $\hat{\mathbf{x}}_{t|t-1}$ and $\mathbf{P}_{t|t-1}$ by Eq.(16) and Eq.(17)<br>$\mathbf{U}_{P,t|t-1}$, $\mathbf{U}_{R,t}$ and $\mathbf{U}_t$ by Eq.(24)

4: Set $k = 1$ and $\hat{\mathbf{x}}_t^{(0)} = \hat{\mathbf{x}}_{t|t-1}$

5: Calculate: $e_{i,t} = \mathrm{w}_{i,t} - \mathbf{s}_{i,t}\mathbf{x}_t$<br>$\mathbf{\Delta}_{P,t}$ and $\mathbf{\Delta}_{R,t}$ by employing Eq.(36,37)<br>$\hat{\mathbf{x}}_{t|t}$ by employing Eq.(38)

6: If $\left\|\hat{\mathbf{x}}_t^{(k)} - \hat{\mathbf{x}}_t^{(k-1)}\right\| / \hat{\mathbf{x}}_t^{(k-1)} \leq \varepsilon$ then $\hat{\mathbf{x}}_{t|t} = \hat{\mathbf{x}}_{t|t}^{(k)}$, go to *step 7*<br>else $k \rightarrow k+1$, go back to *step 5*

7: Update $\mathbf{P}_{t|t}$ by using Eq.(42)<br>$t \rightarrow t+1$ and go back to *step 3*

8: **end for**

## IV. DERIVATION OF THE R-HMKMC-UKF ALGORITHM

Despite its enhanced robustness and flexibility, the HMKMC-UKF algorithm faces two critical challenges in practical implementation: (i) the need to manually select multiple free coefficients, including bandwidths, mixture weight, and non-zero kernel centers, and (ii) numerical instability arising from ill-conditioned matrix inversions and potential loss of positive definiteness in the covariance matrix. To address these limitations, this section presents a robust variant of HMKMC-UKF (R- HMKMC-UKF) that integrates adaptive parameter optimization with numerically stable computational techniques.

### *A. EnPSO algorithm*

Consider the problem of choosing free coefficients, which uses meta-heuristic algorithms, which is currently a prominent technique [31,34,35]. Inspired by this, in this paper, an EnPSO algorithm is developed to calculate and select the above free coefficients automatically. Specifically, EnPSO considers the error expression of HMKMC-UKF as an objective function (OF), in which each particle $u$ represents a set of coefficients to be found, i.e., $u = \begin{bmatrix} \alpha & \beta & d_1 & d_2 & \eta \end{bmatrix}$. The EnPSO algorithm is responsible for finding a set of the above coefficients $\begin{bmatrix} \alpha^* & \beta^* & d_1^* & d_2^* & \eta^* \end{bmatrix}$ such that OF reaches the smallest value. In this paper, the root mean square error (RMSE) criterion is employed as OF ($\mathrm{OF}_{RMSE}$). The schematic representation of the R-HMKMC-UKF algorithm is illustrated in Figure 5.

Inspired by the behavior of swarms in nature, the PSO algorithm is introduced to find optimal solutions for OFs (finding maximum or minimum values) [36]. Each individual in the swarm ($\mathrm{N_{pop}}$), which is considered a particle, carries a potential solution consisting of two attributes: position and velocity. These particles are continuously updated based on their individual and collective experiences. Specifically, they update their velocity according to the formula:

$$v_i^{t+1} = \varsigma . v_i^t + c_1.\mu_1.\left(P_i^{best} - u_i^t\right) + c_2.\mu_2.\left(G^{best} - u_i^t\right) \tag{43}$$

where $u_i^t$ represents the current position of the individual (particle); $v_i^t$ represents the current velocity of the individual (particle); $\varsigma$ is the inertia parameter between [0,1]; $c_1$ and $c_2$ represent the learning coefficients; $P_i^{best}$ denotes the most potential solution of individual $i$; $\mu_1$ and $\mu_2$ are the random numbers between [0,1]; $G^{best}$ is the best global solution.

At the same time, update the position by the formula:

$$u_i^{t+1} = u_i^t + v_i^{t+1} \tag{44}$$

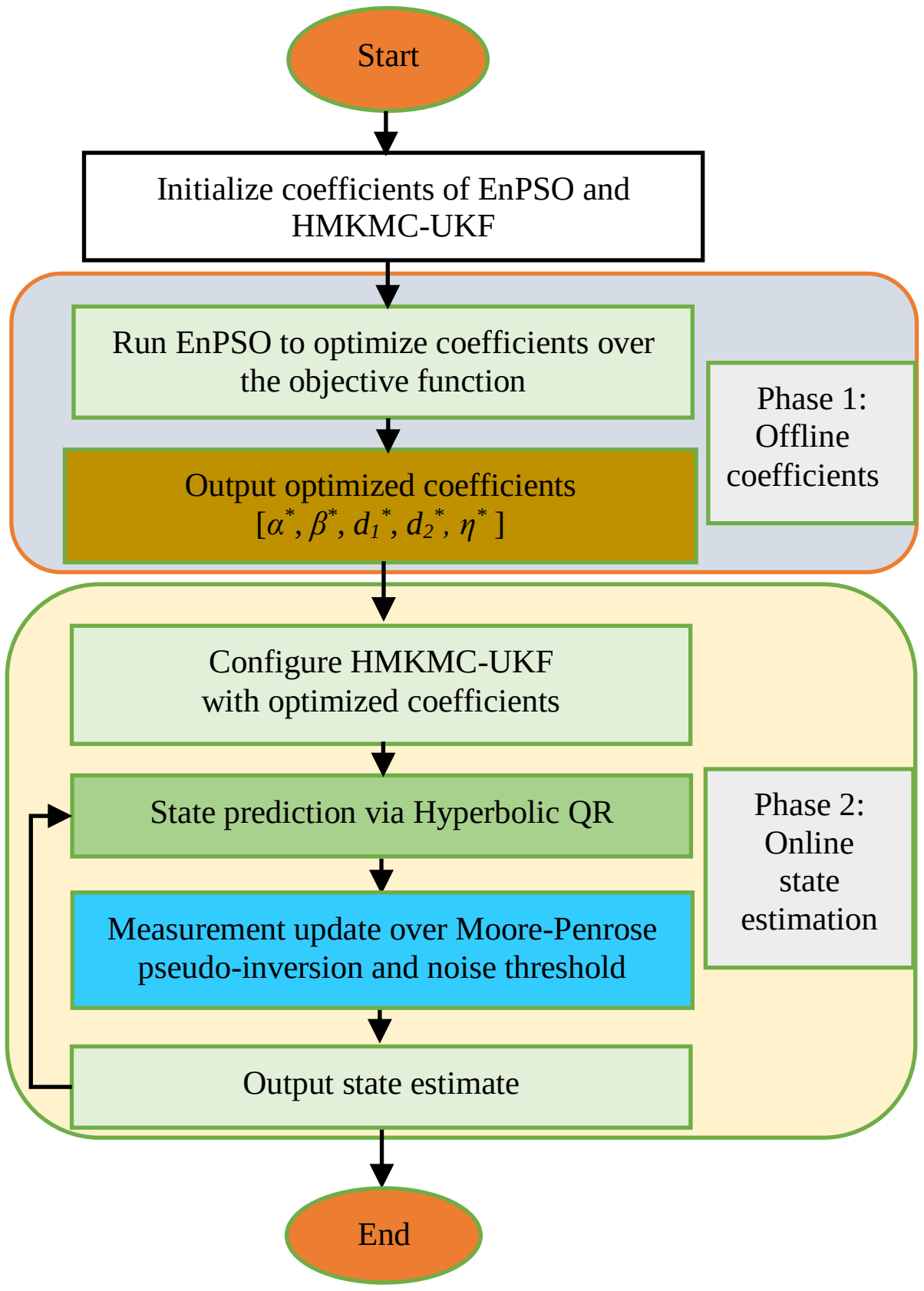

**Fig 5.** Computational workflow of the R-HMKMC-UKF

The above process is repeated until the stopping condition, which can be the number of iterations or the desired accuracy, is satisfied. To increase the ability of PSO to find optimal solutions, some modifications are implemented as follows:

***First modification:*** the values of the parameters $\varsigma$ and $\mu$, which take random values in [0,1], are provided with values through chaotic map sequences to increase diversity and reduce the chance of getting stuck at a local optimum [37]:

$$\varsigma^{t+1} = \cos\left(\gamma.\arccos\left(\varsigma^t\right)\right) \tag{45}$$

$$\mu_j^{t+1} = \cos\left(\gamma.\arccos\left(\mu_j^t\right)\right); \quad j = 1,2 \tag{46}$$

where $\gamma$ is the Chebyshev coefficient.

***Second modification:*** To enrich the initial population diversity, an opposition-based learning is employed [38]. Specifically, the initial population of particles is supplemented with opposition solutions as follows:

$$u_{oi}^t = ub + lb - u_i^t \tag{47}$$

where $u_{oi}^t$ represents opposition solution; $ub$ and $lb$ denote the upper values and lower values of the individuals, respectively.

## *B. Numerical stability enhancement methods*

Considering the problem of numerical stability, in this paper, several techniques have been implemented, including hyperbolic QR decomposition, noise threshold setting, and Moore-Penrose pseudo-inversion.

***Hyperbolic QR decomposition***: Observing the covariance matrix $\mathbf{P}$, it is possible that the computer's rounding error after each iteration causes it to no longer be positive definite and symmetric. Therefore, the Cholesky decomposition condition is not satisfied. For improved numerical robustness, the covariance matrix $\mathbf{P}$ is represented and updated through its square-root factor using QR decomposition [18,19]. Specifically, if the matrix $\mathbf{C} \in \mathbb{R}^{n \times m} (m \geq n)$ satisfies $\mathbf{C}\mathbf{C}^T = \mathbf{P}$, then QR decomposition on $\mathbf{C}^T$ is achieved as follows:

$$\mathbf{C}^T = \mathbf{D}\left[\mathbf{T} \quad \mathbf{0}\right]^T \tag{48}$$

where $\mathbf{T} \in \mathbb{R}^{n \times n}$ represents a upper triangular matrix; $\mathbf{D} \in \mathbb{R}^{m \times m}$ represents a orthogonal matrix with $\mathbf{D}^T\mathbf{D} = \mathbf{I}_m$. Then, $\mathbf{P}$ can be rewritten by:

$$\mathbf{P} = \mathbf{C}\mathbf{C}^T = \mathbf{T}^T\mathbf{T} \tag{49}$$

It can be observed that in Eq.(17), the matrix $\mathbf{P}$ may be affected by negative weights, which makes it difficult to find $\mathbf{P} = \mathbf{C}\mathbf{C}^T$. Some papers have presented techniques to eliminate this problem, such as the one-rank update [20] and modifying the parameters of UT [15],… However, these solutions are only effective in some specific scenarios, or even the updated matrix is not satisfactory. To thoroughly solve this problem [19], $\mathbf{F}$-orthogonal hyperbolic QR decomposition is implemented in HMKMC-UKF, in which $\mathbf{L} \in \mathbb{R}^{m \times m}$ the matrix is called $\mathbf{F}$-orthogonal if $\mathbf{L}^T\mathbf{F}\mathbf{L} = \mathbf{F}$ ($\mathbf{F} = diag[\pm 1]$ is the signature matrix). Then, the matrix $\mathbf{P}_{t|t-1}$ can be rewritten as:

$$\mathbf{P}_{t|t-1} = \left[\Xi_t, \mathbf{J}_{Q_t}\right]\mathbf{F}\left[\Xi_t, \mathbf{J}_{Q_t}\right]^T \tag{50}$$

with

$$J = diag\left[sign\left(\psi_c^0\right),...,sign\left(\psi_c^{2n}\right)\right] \tag{51}$$

$$\Xi_t = \left[\sqrt{\left|\psi_c^0\right|}\left(\mathbf{f}\left(\phi_{t-1|t-1}^1\right) - \hat{\mathbf{x}}_{t|t-1}\right),...,\sqrt{\left|\psi_c^{2n}\right|}\left(\mathbf{f}\left(\phi_{t-1|t-1}^{2n}\right) - \hat{\mathbf{x}}_{t|t-1}\right)\right] \tag{52}$$

where $\mathbf{J}_{Q_t}$ is the square root matrix of $\mathbf{Q}_t$. Next, applying the hyperbolic QR decomposition on $\left[\Xi_t, \mathbf{J}_{Q_t}\right]^T$ and $\mathbf{F}$, Eq.(50) can be expressed as:

$$\mathbf{P}_{t|t-1} = \left[\mathbf{T}^T, \mathbf{0}\right]\mathbf{D}^T \times \mathbf{F} \times \mathbf{D}\begin{bmatrix}\mathbf{T}\\\mathbf{0}\end{bmatrix} = \left[\mathbf{T}^T, \mathbf{0}\right]\mathbf{F}\begin{bmatrix}\mathbf{T}\\\mathbf{0}\end{bmatrix} \tag{53}$$

**Remark 4**: It can be observed that when the first $n$ diagonal elements of the matrix $\mathbf{F}$ are equal, Eq.(53) becomes Eq.(49), which can be achieved by manually replacing the positions of the weights in Eq.(51) and Eq.(52). Furthermore, this process can be adjusted automatically based on the ***jqr*** function [39].

Then, the square root matrix of $\mathbf{P}_{t|t-1}$ can be calculated by:

$$\mathbf{J}_{P_{t|t-1}} = jqr\left\{\left[\Xi_t, \mathbf{J}_{Q_t}\right]^T, \mathbf{F}\right\} \tag{54}$$

In summary, Eq.(14) is re-represented as follows:

$$\phi_{t-1|t-1}^{\ell} = \begin{cases} \hat{\mathbf{x}}_{t-1|t-1} & ;\ell = 0 \\ \hat{\mathbf{x}}_{t-1|t-1} + \left(\sqrt{(n+\tau)}\mathbf{J}_{P_{t-1|t-1}}\right)_{\ell} & ;\ell = 1,2,..,n \\ \hat{\mathbf{x}}_{t-1|t-1} - \left(\sqrt{(n+\tau)}\mathbf{J}_{P_{t-1|t-1}}\right)_{\ell-n} & ;\ell = n+1,..,2n \end{cases} \tag{55}$$

***Moore-Penrose pseudo-inversion***: Another concern arises from Eq. (39), which involves a matrix inversion that may become singular. To ensure numerical stability, additional regularization techniques are necessary. Let the inverted term in the gain matrix be denoted as $\tilde{\mathbf{B}}_t\tilde{\mathbf{P}}_{t|t-1}\tilde{\mathbf{B}}_t^T + \tilde{\mathbf{R}}_t = \mathbf{P}_{inverse}$, then the Moore-Penrose pseudo-inverse matrix $\mathbf{P}_{inverse}^{+}$, which is obtained based on SVD, is utilized in place of the conventional matrix inversion $\mathbf{P}_{inverse}^{-}$. Specifically:

$$\mathbf{P}_{inverse} = \mathbf{\Lambda L \Theta}^T \tag{56}$$

where $\mathbf{\Lambda} \in \mathbb{R}^{n \times n}$ and $\mathbf{\Theta} \in \mathbb{R}^{n \times n}$ denote the orthogonal matrices; $\mathbf{L} \in \mathbb{R}^{n \times n}$ stands for a diagonal matrix containing singular values.

The pseudoinverse is formed by inverting the non-zero elements of $\mathbf{L}$ to obtain $\mathbf{L}^{+}$, yielding:

$$\mathbf{P}_{inverse}^{+} = \mathbf{\Theta L}^{+}\mathbf{\Lambda}^T \tag{57}$$

It can be observed that when $\mathbf{P}_{inverse}$ is not singular then $\mathbf{P}_{inverse}^{+} = \mathbf{P}_{inverse}^{-}$, conversely when $\mathbf{P}_{inverse}$ is singular then $\mathbf{P}_{inverse}^{+}$ still exists. Then, the gain matrix $\mathbf{K}$ is rewritten as:

$$\tilde{\mathbf{K}}_t = \tilde{\mathbf{P}}_{t|t-1}\tilde{\mathbf{B}}_t^T\mathbf{P}_{inverse}^{+} \tag{58}$$

***Noise threshold setting***: Additionally, an additional measure of numerical stability is implemented in this paper as follows: it can be easily observed that the inversions $\mathbf{\Delta}_{P,t}^{-1}$ and $\mathbf{\Delta}_{R,t}^{-1}$, which involve unusually large noise, can cause them to become zero due to computer rounding. To avoid this problem, a threshold value is added, i.e.:

$$\Delta_{i,t} = \max\left\{\eta\exp\left[-\frac{(e_i-d_1)^2}{2\alpha^2}\right] + \frac{(1-\eta)16\beta^3}{\left[4\beta^2+(e_{i,t}-d_2)^2\right]^2}, 10^{-10}\right\} \tag{59}$$

Finally, incorporating the EnPSO algorithm and the above numerical stability enhancement methods into HMKMC-UKF yields the R-HMKMC-UKF algorithm, whose pseudocode is illustrated in **Algorithm 2**.

## V. CONVERGENCE AND COMPLEXITY ANALYSIS

### *A. Convergence Analysis*

The state update in the proposed HMKMC-UKF involves solving a fixed-point equation derived from maximizing the heterogeneous multi-kernel correntropy criterion. This subsection establishes sufficient conditions under which the associated fixed-point iteration converges to a unique solution. Note that the robust variant R-HMKMC-UKF includes EnPSO, whose convergence is beyond the scope of this deterministic analysis.

**Algorithm 2** R-HMKMC-UKF pseudocode

**Phase 1:** Offline parameter optimization

Initialization: $N_{pop}$, *max_iter*, search boundaries<br>
**while** $i < max_iter$ **do**<br>
Update velocity and position of particles using Eqs. (43)-(46).<br>
Evaluate the objective function over the OF<br>
Update personal best ($P^{best}$) and global best ($G^{best}$)<br>
**end while**<br>
**Output**: The optimal parameter set $\left[\alpha^* \quad \beta^* \quad d_1^* \quad d_2^* \quad \eta^*\right]$

**Phase 2:** Online real-time state estimation

Configure HMKMC-UKF with optimized parameters<br>
**for** $t$ = 1, 2, ... **do**<br>
*Prediction step*: Compute: $\hat{\mathbf{x}}_{t|t-1}$ by Eq.(16) and $\mathbf{P}_{t|t-1}$ over Hyperbolic QR (Eq. 54)-(55).<br>
*Measurement update*: Set $k = 1$ and $\hat{\mathbf{x}}_t^{(0)} = \hat{\mathbf{x}}_{t|t-1}$<br>
**while** $\left\|\hat{\mathbf{x}}_t^{(k)} - \hat{\mathbf{x}}_t^{(k-1)}\right\| / \hat{\mathbf{x}}_t^{(k-1)} > \varepsilon$ **do**<br>
Compute weights $\Delta_{i,t}$ using optimized parameters and noise threshold (Eq.59)<br>
Update state estimate $\hat{\mathbf{x}}_{t|t}^{(k)}$ using Eq. (38) and Moore-Penrose inversion (Eq. 58).<br>
$k \leftarrow k+1$<br>
**end while**<br>
Update $\mathbf{P}_{t|t}$ via Eq.(42)<br>
**end for**

Let us denote the state estimate at time $t$ as $\mathbf{x} \in \mathbb{R}^n$. From Eq. (34) in the main text, the fixed-point mapping is given by:

$$\mathbf{x} = h(\mathbf{x}) := \left(\mathbf{S}^T\mathbf{\Delta S}\right)^{-1}\left(\mathbf{S}^T\mathbf{\Delta W}\right) \tag{60}$$

We aim to apply the Banach fixed-point theorem (contraction mapping principle) [40]. The following lemma provides the foundational requirement.

**Lemma 1** (Banach Fixed-Point Theorem):

Let $\mathfrak{I}_\gamma = \left\{\mathbf{x} \in \mathbb{R}^n : \|\mathbf{x}\|_1 \leq \gamma\right\}$ be a closed ball under the $\ell_1$-norm. If there exist constants $\gamma > 0$ and $0 < \eta < 1$ such that $h(\mathfrak{I}_\gamma) \subseteq \mathfrak{I}_\gamma$ and $\left\|\nabla_x h(x)\right\|_1 \leq \eta$ for all $\mathbf{x} \in \mathfrak{I}_\gamma$, then $h(.)$ is a contraction on $\mathfrak{I}_\gamma$, and the fixed-point iteration $\mathbf{x}_{t+1} = h(\mathbf{x}_t)$ converges to a unique fixed point in $\mathfrak{I}_\gamma$. We now establish two theorems that guarantee the conditions of Lemma 1.

**Theorem 1** (Boundedness of the Mapping):

Define the constant:

$$\zeta = \frac{\sqrt{n}\sum_{i=1}^{N}\left\|\mathbf{s}_i^T\right\|_1 |w_i|}{\lambda_{\min}\left[\sum_{i=1}^{N}\mathbf{s}_i\mathbf{s}_i^T\right]} \tag{61}$$

Suppose $\gamma > \zeta$. Let $\Omega(\alpha,\beta)$ be the function

$$\Omega(\alpha,\beta) = \frac{\sqrt{n}\sum_{i=1}^{N}\left\|\mathbf{s}_i^T\right\|_1 |w_i|}{\lambda_{\min}\left[\sum_{i=1}^{N}\Delta_i^{\max}(\alpha,\beta,\gamma)\mathbf{s}_i\mathbf{s}_i^T\right]} \tag{62}$$

where

$$\Delta_i^{\max}(\alpha,\beta,\gamma) = \eta\frac{\left(|w_i|+\gamma\|\mathbf{s}_i\|_1\right)^2}{\alpha^2} + (1-\eta)\frac{16\left(|w_i|+\gamma\|\mathbf{s}_i\|_1\right)^2}{\beta^2\left(4\beta^2\right)^2} \tag{63}$$

If there exist $\alpha^*$ and $\beta^*$ such that $\Omega(\alpha^*,\beta^*) = \gamma$, and if the kernel parameters satisfy $\alpha \geq \alpha^*$ and $\beta \geq \beta^*$, then:

$$\|h(\mathbf{x})\|_1 \leq \gamma, \forall \mathbf{x} \in \mathfrak{I}_\gamma \tag{64}$$

***Proof***: For any $\mathbf{x} \in \mathfrak{I}_\gamma$, we have $|e_i| \leq |w_i| + \|\mathbf{s}_i\|_1\|\mathbf{x}\|_1 \leq |w_i| + \gamma\|\mathbf{s}_i\|_1$. Since both the Gaussian and Versoria kernels are bounded above by 1, it follows that $\Delta_i(\mathbf{x}) \leq \Delta_i^{\max}(\alpha,\beta,\gamma)$. Consequently, the denominator matrix in Eq.(60) satisfies:

$$\mathbf{S}^T\Delta(\mathbf{x})\mathbf{S} \geq \lambda_{\min}\left[\sum_{i=1}^{N}\Delta_i^{\max}(\alpha,\beta,\gamma)\mathbf{s}_i\mathbf{s}_i^T\right]\mathbf{I} \tag{65}$$

Using norm inequalities and the fact that $\left\|\mathbf{S}^T\Delta\mathbf{W}\right\|_1 \leq \sum_i \|\mathbf{s}_i\|_1|w_i|$, we obtain $\|h(\mathbf{x})\|_1 \leq \Omega(\alpha,\beta)$. By construction, $\Omega(\alpha,\beta)$ is continuous and strictly decreasing in both $\alpha$ and $\beta$, with $\lim_{\alpha,\beta\to\infty}\Omega(\alpha,\beta) = \xi$. Since $\gamma > \xi$, a unique pair $(\alpha^*,\beta^*)$ exists such that $\Omega(\alpha^*,\beta^*) = \gamma$. For any $\alpha \geq \alpha^*$ and $\beta \geq \beta^*$, we have $\Omega(\alpha^*,\beta^*) \leq \gamma$, which completes the proof.

**Theorem 2** (Contraction Property): Assume the conditions of Theorem 1 hold. Define the function:

$$\mho(\alpha,\beta) = \frac{2\sqrt{n}\sum_{i=1}^{N}\left(|w_i|+\gamma\|\mathbf{s}_i\|_1\right)\|\mathbf{s}_i\|_1\left(\gamma\left\|\mathbf{s}_i\mathbf{s}_i^T\right\|_1+\|\mathbf{s}_i w_i\|_1\right)}{\min\left(\alpha^2,\beta^2\right)\lambda_{\min}\left[\sum_{i=1}^{N}\Delta_i^{\min}(\alpha,\beta,\gamma)\mathbf{s}_i\mathbf{s}_i^T\right]} \tag{66}$$

where $\Delta_i^{\min}(\alpha,\beta,\gamma)$ is a positive lower bound on $\Delta_i(\mathbf{x})$ over $\mathfrak{I}_\gamma$, guaranteed when $d_1, d_2$ are chosen near the dominant modes of the error distribution and $\alpha,\beta$ are not excessively small.

Then, for any $0 < \eta < 1$, if there exist $\alpha^+ > 0$ and $\beta^+ > 0$ such $\mho(\alpha^+,\beta^+) = \eta$, and if the kernel parameters satisfy:

$$\alpha \geq \max(\alpha^*,\alpha^+) \text{ and } \beta \geq \max(\beta^*,\beta^+) \tag{67}$$

it follows that

$$\|\nabla_{\mathbf{x}} h(\mathbf{x})\|_1 \leq \eta < 1, \forall \mathbf{x} \in \mathfrak{I}_\gamma \tag{68}$$

***Proof***: Differentiating Eq.(60) yields:

$$\begin{aligned}\frac{\partial h}{\partial x_j} = &-\left(\mathbf{S}^T\mathbf{\Delta}\mathbf{S}\right)^{-1}\left[\sum_{i=1}^{N}\mathbf{s}_i\frac{\partial\Delta_i}{\partial e_i}s_{ij}\mathbf{s}_i^T\right]h(\mathbf{x}) \\ &+\left(\mathbf{S}^T\mathbf{\Delta}\mathbf{S}\right)^{-1}\left[\sum_{i=1}^{N}\mathbf{s}_i^T\frac{\partial\Delta_i}{\partial e_i}s_{ij}w_i\right]\end{aligned} \tag{69}$$

The derivatives of the kernel components satisfy:

$$\left|\frac{\partial}{\partial e}\left[\frac{e^2}{\alpha^2}\exp\left(-\frac{(e-d_1)^2}{2\alpha^2}\right)\right]\right| \leq \frac{G_\alpha}{\alpha^2} \tag{70}$$

$$\left|\frac{\partial}{\partial e}\left[\frac{16e^2}{\left[\beta^2\left(4\beta^2+(e-d_2)^2\right)^2\right]^2}\right]\right| \leq \frac{V_\beta}{\beta^2} \tag{71}$$

for some constants $G_\alpha, V_\beta > 0$ depending on $\gamma, d_1, d_2$. Thus,

$$\left|\frac{\partial\Delta_i}{\partial e_i}\right| \leq \frac{V_i}{\min\left(\alpha^2,\beta^2\right)} \tag{72}$$

where $V_i$ aggregates the contributions from both kernel components.

Combining Eq.(69)-Eq.(72) with norm bounds and the result from Theorem 1, we obtain the upper bound Eq.(66). The function $\mho(\alpha,\beta)$ is continuous and strictly decreasing in $\alpha$ and $\beta$, with $\lim_{\alpha,\beta\to\infty}\mho(\alpha,\beta) = 0$. Therefore, for any $0 < \eta < 1$, a unique pair $(\alpha^+,\beta^+)$ exists such that $\mho(\alpha^+,\beta^+) = \eta$. Choosing $\alpha$ and $\beta$ as in Eq.(67) ensures $\|\nabla h(\mathbf{x})\|_1 \leq \eta < 1$, completing the proof.

By Lemma 1, Theorems 1 and 2 together guarantee that the fixed-point iteration in the HMKMC-UKF converges to a unique solution, provided that: (i) the kernel bandwidths $\alpha$ and $\beta$ are sufficiently large (i.e., not too small); (ii) the kernel centers $d_1$ and $d_2$ are selected within a neighborhood of the dominant error modes to ensure $\Delta_i(\mathbf{x})$ remains bounded away from zero; (iii) the initial estimate lies within $\mathfrak{I}_\gamma$.

In short, this analysis extends the convergence framework of [40] to the heterogeneous, non-zero-centered kernel setting. It explains the empirical observation that excessively small bandwidths, while theoretically enhancing outlier rejection, can lead to numerical divergence. This will be validated based on simulation results in Part VI.

## *B. Computational complexity*

To quantitatively assess the computational burden of the proposed HMKMC-UKF, we analyze its floating-point operations (FLOPs) and compare them with those of the standard UKF. Let $n$ denote the dimension of the augmented state vector (including disturbance states) and $m$ the measurement dimension. The HMKMC-UKF involves a fixed-point iteration in the update step, with an average number of iterations denoted by $\overline{t}$. As summarized in Table I, the dominant operations include Cholesky decomposition, matrix multiplications, and kernel evaluations. The total computational complexity of the proposed HMKMC-UKF is given by:

$$\begin{aligned} T_{HMKMC-UKF} &= 12n^3 + 4n^2m + 8m^3 + O\left(n^2 + m^2\right) \\ &+ \overline{t}\begin{bmatrix} 2m^3 + 2n^3 + 4n^2m + 6m^2n + 4n^2 \\ +2m^2 + 2nm + 6n + 6m + (n+m) \end{bmatrix} \end{aligned} \tag{73}$$

where $(n+m)$ the term accounts for the exponential evaluations required only by the Gaussian kernel component; the Versoria component incurs no such cost.

In contrast, the standard UKF, without robust correntropy-based weighting, exhibits the following complexity:

$$T_{UKF} = 12n^3 + 4n^2m + 8m^3 + O\left(n^2 + m^2\right) \tag{74}$$

The HMKMC-UKF introduces additional computational overhead due to the iterative reweighting mechanism and heterogeneous kernel evaluation. However, this increase remains moderate in practice, as the average iteration count $\overline{t}$ is typically small. Moreover, the absence of exponential operations in the Versoria branch mitigates the cost of kernel computation, making the overall complexity comparable to other robust correntropy-based filters while offering superior modeling flexibility for multimodal and asymmetric non-Gaussian noise.

**TABLE I COMPUTATIONAL COMPLEXITIES OF SOME EQUATIONS**

| Equation | Addition Subtraction and Multiplication | Division, Matrix Inversion, Cholesky Decomposition, and Exponentiation |
| --- | --- | --- |
| (38) | $4nm$ | $0$ |
| (39) | $4n^2m+4nm^2-3nm$ | $O(m^3)$ |
| (40) | $2n^3$ | $n$ |
| (41) | $2m^3$ | $m$ |
| (42) | $4n^3+6n^2m-2n^2+2nm^2-nm$ | $0$ |

## VI. SIMULATION RESULTS

In this section, the performance of the proposed algorithm is compared with existing algorithms, including Huber-UKF [9], MCC-UKF [22, 24], and MMC-UKF [9, 26] for the task of IEEE-30bus power system state estimation and land vehicle navigation under complex conditions. Specifically, simulation results were obtained with a total sample time of T = 100 and 100 independent Monte Carlo runs per run on a Core i7-5600U CPU at 2.60 GHz. In addition, the root mean square error (RMSE) plays the role of measuring the accuracy of the algorithm, which is defined as:

$$\text{RMSE}(t) = \sqrt{\frac{1}{MC}\sum_{i=1}^{MC}\left\|\mathbf{x}_i(t) - \hat{\mathbf{x}}_i(t)\right\|_2^2} \tag{75}$$

where $MC$ represents the number of Monte Carlo experiments.

Additionally, the values of the free coefficients utilized in the compared algorithms are provided in Table II, which are adopted from previously published studies [9, 15, 26].

**TABLE II: VALUES OF COEFFICIENTS**

| Algorithm \ Coefficient | Center value | Bandwidth |
| --- | --- | --- |
| MCC-UKF | ./. | $\alpha = 10$ |
| MMC-UKF | ./. | $\alpha_1 = 6; \alpha_2 = 12$ |
| HMKMC-UKF | $d_1 = 3; d_2 = -3$ | $\beta = 1.5; \alpha = 6$ |

In addition, some of the noise models affecting the systems are described as follows:

① Bimodal Gaussian mixture noise and outliers:

$$\mathbf{r}_{bgm} \simeq 0.3N(3.0,1.0) + 0.4N(0,50) + 0.3N(-3.0,0.5) \tag{76}$$

② Asymmetry Gaussian mixture noise and outliers:

$$\mathbf{r}_{agm} \simeq 0.2N(3.0,1.0) + 0.6N(0,50) + 0.2N(-5.0,10^{-2}) \tag{77}$$

where $N(3.0,1.0)$ denotes the Gaussian distribution with mean 3.0 and variance 1.0; other distributions are similar.

Regarding the EnPSO initialization, the search boundaries for the free coefficients are strictly set to $\alpha \in [0.5, 5.0]$, $\beta \in [0.5, 3.0]$, $d_1, d_2 \in [-5, 5]$, and $\eta \in [0.01, 0.99]$ to ensure theoretical convergence and prevent kernel degeneration.

### *A. Performance evaluation of the EnPSO algorithm*

One of the classic methods for testing the capabilities of optimization algorithms is to perform a search over benchmark functions (BFs). On this basis, the EnPSO algorithm designed in this paper will be compared with the original PSO and the whale optimization algorithm (WOA) [41].

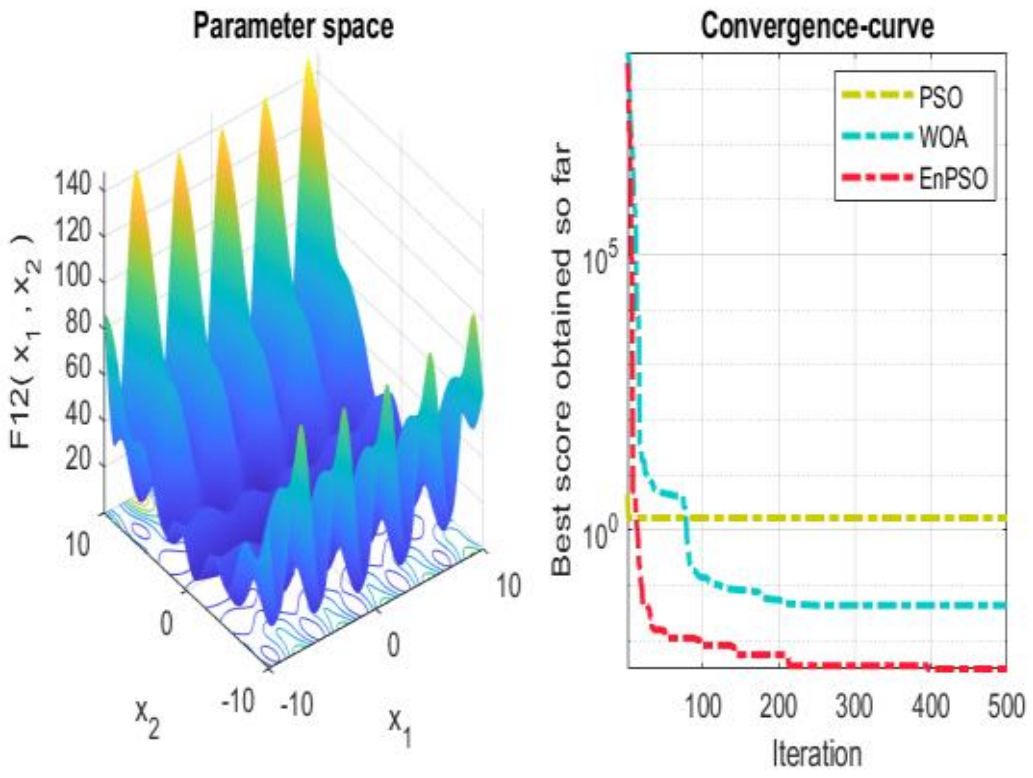

**Fig. 6.** Compare the performance of the OA

The result of performing the search on the 12$^{th}$ BF, in which the initial condition is set as $N_{pop} = 30$, is illustrated in Figure 6. It can be easily observed that EnPSO achieves better performance than PSO and WOA. Continuing to perform tests on other BFs, the results obtained show that EnPSO has achieved good competitiveness.

### *B. IEEE-30bus power system state estimation*

Consider the IEEE-30bus power system [15,31], in which the initial state $\mathbf{x}_0$ is employed as in [42], $\mathbf{P}_{0|0} = 10^{-2}$, $\mathbf{Q}_t = 10^{-5}\mathbf{I}_n$ ($n$ = 59, number of states), $\mathbf{R}_t = 10^{-2}\mathbf{I}_m$ ($m$ = 172, number of measurements) and process noise $\mathbf{q}_t \simeq N(0, 0.5)$.

Additionally, the state transition function $f\left(\mathbf{x}_{t-1}\right)$ is derived from Holt's two-parameter exponential smoothing technique and the measurement function $g\left(\mathbf{x}_t\right)$ can be described by:

$$
\begin{cases}
P_{i,t} = \sum_{j=1}^{N} \left|G_{i,t}\right|\left|G_{j,t}\right|\left(T_{ij}\cos\vartheta_{ij,t} + Z_{ij}\sin\vartheta_{ij,t}\right) \\
Q_{i,t} = \sum_{j=1}^{N} \left|G_{i,t}\right|\left|G_{j,t}\right|\left(T_{ij}\sin\vartheta_{ij,t} - Z_{ij}\cos\vartheta_{ij,t}\right) \\
P_{ij,t} = G_{i,t}^{2}\left(T_{gi} + T_{ij}\right) - \left|G_{i,t}\right|\left|G_{j,t}\right|\left(T_{ij}\cos\vartheta_{ij,t} + Z_{ij}\sin\vartheta_{ij,t}\right) \\
Q_{ij,t} = -G_{i,t}^{2}\left(F_{gi} + F_{ij}\right) - \left|G_{i,t}\right|\left|G_{j,t}\right|\left(T_{ij}\sin\vartheta_{ij,t} - Z_{ij}\cos\vartheta_{ij,t}\right)
\end{cases}
\tag{78}
$$

where $\vartheta_{ij,t} = \vartheta_{i,t} - \vartheta_{j,t}$ ($1 \le i, j \le 30$) denotes the voltage phase difference at time $t$ between the $i$ and $j$ nodes; $T_{gi}$ and $Z_{gi}$ stand for the conductance and the susceptance of the Shunt at bus $i$; $Q_{i,t}$ and $P_{i,t}$ stand for the reactive power injection and the real power injection at time $t$ of node $i$; $|G|$ denote the voltage magnitude; $T_{ij}$ and $Z_{ij}$ denote the conductance and susceptance of the line between the $i$ and $j$ nodes; $P_{ij,t}$ and $Q_{ij,t}$ represent the real power flow and the reactive power flow at time $t$ between nodes $i$ and $j$, respectively.

***Scenario 1:*** *Influenced by noise* $\mathbf{r}_{bgm}$

In this scenario, the power system is subject to measurement noise $\mathbf{r}_{bgm}$ throughout the entire considered time interval, with the corresponding estimation error presented in Figures 7 and 8.

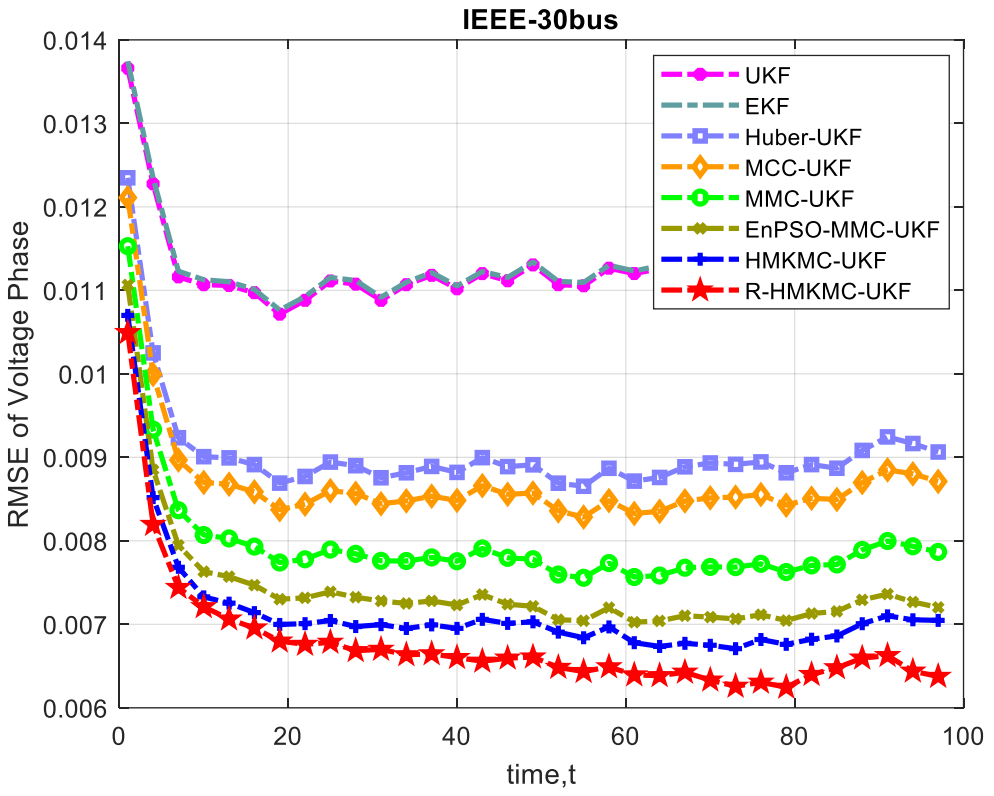

**Fig. 7.** Estimation error of voltage phase under scenario 1.

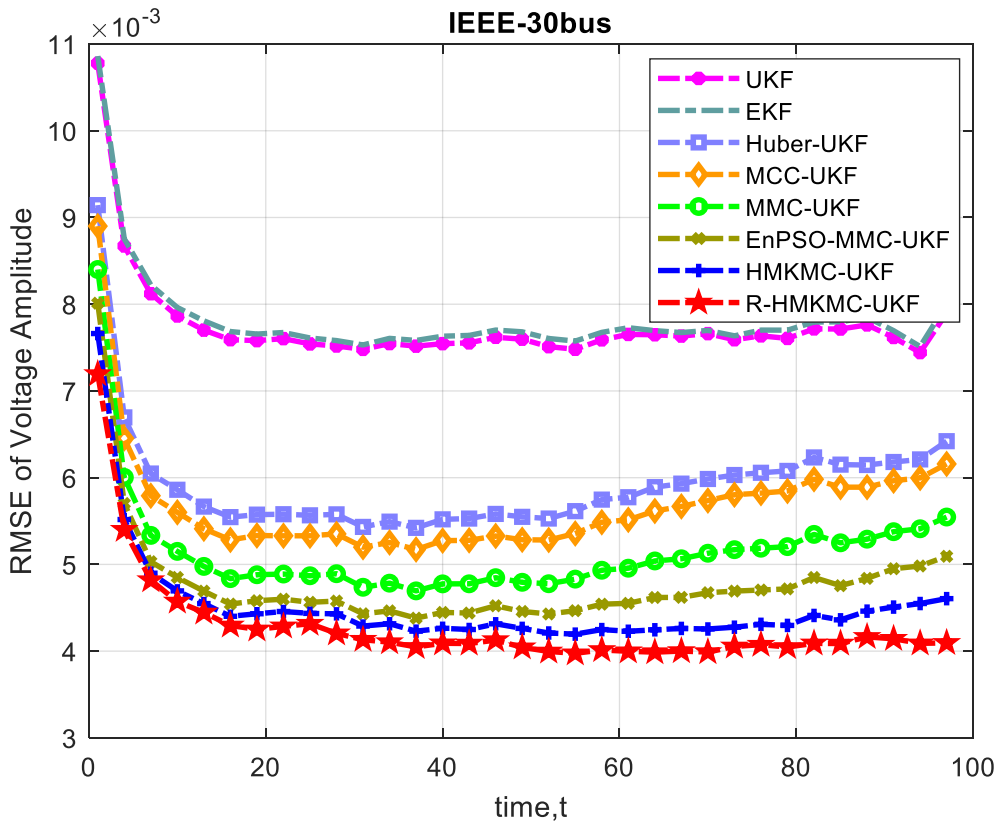

**Fig. 8.** Estimation error of voltage amplitude under scenario 1.

The results show that the proposed R-HMKMC-UKF algorithm achieves superior accuracy and stability. This superior performance stems from its heterogeneous multi-kernel structure: the Gaussian component accurately captures noise with a near-Gaussian distribution, while the heavily tailed Versoria core suppresses impulse outliers without exponential computation. Unlike the homogeneous or fixed-mean zero kernel used in previous works [28-30], the flexibility in the mean of each component kernel and the ability to compensate for each other's shortcomings in the HMKC criterion proved effective when it came to overcoming non-Gaussian noise with multimodal distributions. Specifically, in voltage amplitude estimation, it achieved higher accuracy than MMC-UKF, MCC-UKF, and UKF by 30%, 35%, and 41%, respectively.

***Scenario 2:*** *Bad data condition*

In scenario 2, the robustness of R-HMKMC-UKF is tested, where at the $45^{th}$ time, the measurement contains bad data, i.e., mismeasured real power is reduced by 15% while $\mathbf{r}_{agm}$ measurement noise still affects the system. The results of voltage phase and voltage amplitude estimation are illustrated in Figures 9, 10, and Table III.

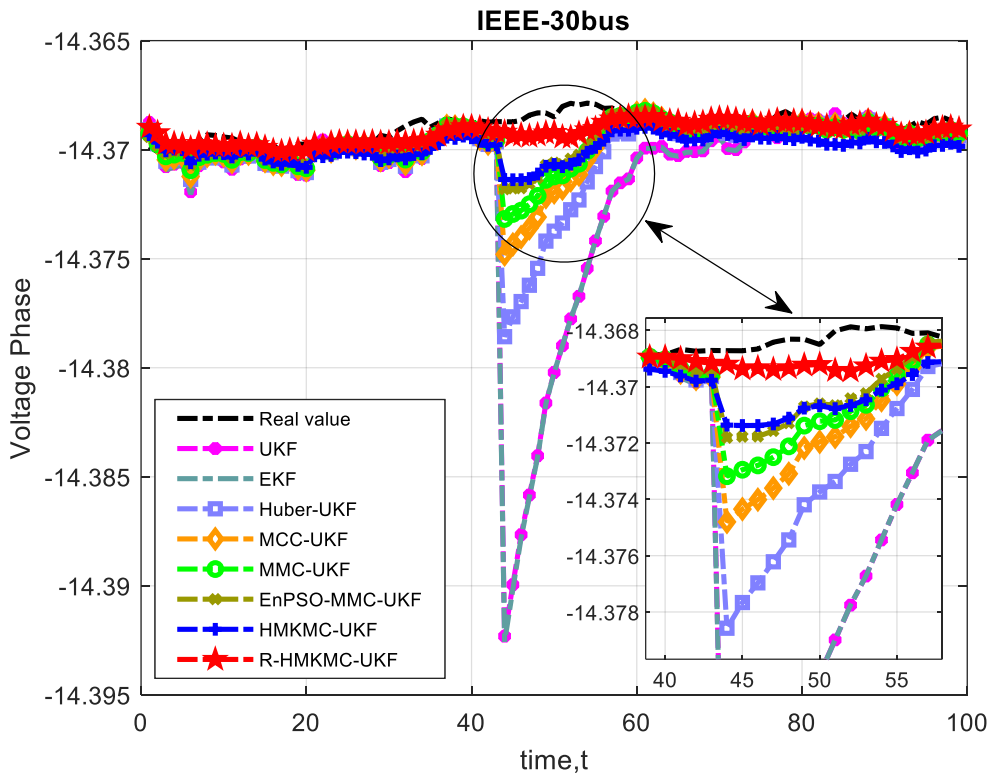

**Fig. 9.** Estimation of voltage phase under scenario 2.

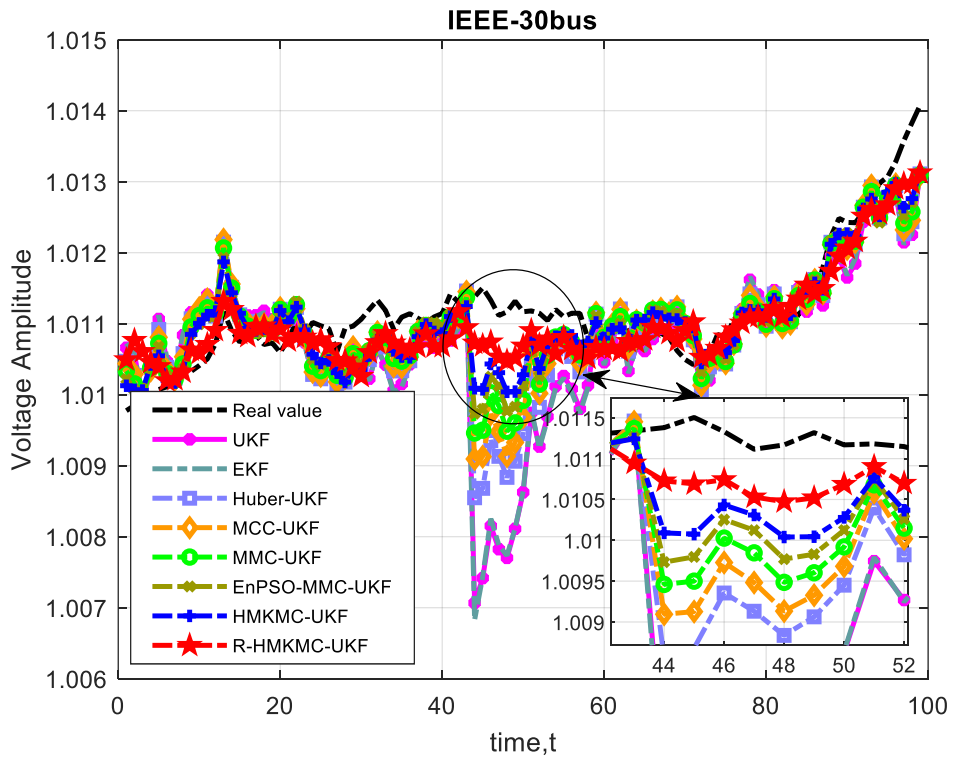

**Fig. 10.** Estimation of voltage amplitude under scenario 2.

From the results presented, it is evident that while EnPSO-MMC-UKF outperforms the fixed-parameter MMC-UKF, it still lacks the heavy-tailed rational-form robustness of the Versoria kernel and the ability to model asymmetric/multimodal biases via non-zero centers. The proposed algorithm R-HMKMC-UKF exhibits remarkable resilience, maintaining stable estimation with minimal deviation, whereas conventional filters suffer significant transient spikes and slow recovery. This robustness is attributed to three synergistic mechanisms: (i) the Versoria kernel’s algebraic tail decay, which inherently downweights large residuals; (ii) EnPSO-based adaptive tuning of kernel parameters to match the evolving error distribution; and (iii) the numerical stabilization techniques, which prevent numerical instability during covariance updates, a critical enhancement absent in existing algorithms.

**TABLE III VOLTAGE ESTIMATION RESULTS UNDER SCENARIO 2**

| Algorithm \ RMSE | Voltage Phase | Voltage Amplitude |
| --- | --- | --- |
| UKF | 0.010513 | 0.008073 |
| EKF | 0.010545 | 0.008117 |
| Huber-UKF | 0.008797 | 0.007737 |
| MCC-UKF | 0.008481 | 0.007513 |
| MMC-UKF | 0.007844 | 0.006991 |
| EnPSO-MMC-UKF | 0.007367 | 0.006503 |
| HMKMC-UKF | 0.007052 | 0.005904 |
| R-HMKMC-UKF | **0.006682** | **0.004896** |

### *C. Land vehicle navigation*

The performance of the proposed algorithm is further verified through the land vehicle navigation process, in which the state and measurement equations are provided as follows [23]:

$$\mathbf{x}_t = \begin{bmatrix} 1 & 0 & \Delta T & 0 \\ 0 & 1 & 0 & \Delta T \\ 0 & 0 & 1 & 0 \\ 0 & 0 & 0 & 1 \end{bmatrix} \mathbf{x}_{t-1} + \mathbf{q}_{t-1} \tag{79}$$

$$\mathbf{y}_t = \begin{bmatrix} -1 & 0 & -1 & 0 \\ 0 & -1 & 0 & -1 \end{bmatrix} \mathbf{x}_{t-1} + \mathbf{r}_t \tag{80}$$

where $\mathbf{x}_t = \begin{bmatrix} \mathbf{x}_{1,t} & \mathbf{x}_{2,t} & \mathbf{x}_{3,t} & \mathbf{x}_{4,t} \end{bmatrix}^T$ is the state vector (including east velocity, east position, north velocity, and north position ), and $\Delta T = 0.3$ is the time interval.

In addition, the error covariance matrix $\mathbf{P}_{1|0}$, the prior estimate $\hat{\mathbf{x}}_{1|0}$, and the real state $\mathbf{x}_0$ are initialized by:

$$\mathbf{P}_{1|0} = diag \begin{bmatrix} 900 & 900 & 4 & 4 \end{bmatrix} \tag{81}$$

$$\hat{\mathbf{x}}_{1|0} = \begin{bmatrix} 1 & 1 & 1 & 1 \end{bmatrix}^T \tag{82}$$

$$\mathbf{x}_0 = \begin{bmatrix} 0 & 10 & \tan(\pi/3) & 10 \end{bmatrix}^T \tag{83}$$

***Scenario 3:*** *Influenced by noise* $\mathbf{r}_{bgm}$

In this scenario, to validate generalizability beyond power systems, consider that the vehicle navigation process is influenced by the noise $\mathbf{r}_{bgm}$, in which the RMSE results obtained for the estimated position and velocity are illustrated in Figures 11 and 12. According to the estimation outcomes, it is easy to see that R-HMKMC-UKF maintains superior accuracy and stability in estimating both position and velocity, significantly outperforming MMC-UKF and other competitors. With the numerical stability enhancement measures and the support from EnPSO, the proposed algorithm easily overcomes the influence of non-Gaussian noise. In addition, comparing HMKMC-UKF and MMC-UKF, the combination of two Gaussian-Versoria kernel functions outperforms Gaussian-Gaussian. This cross-domain success confirms that the proposed framework is not application-specific but rather a general-purpose solution for nonlinear state estimation under complex non-Gaussian disturbances, fulfilling a key desideratum in modern filtering theory.

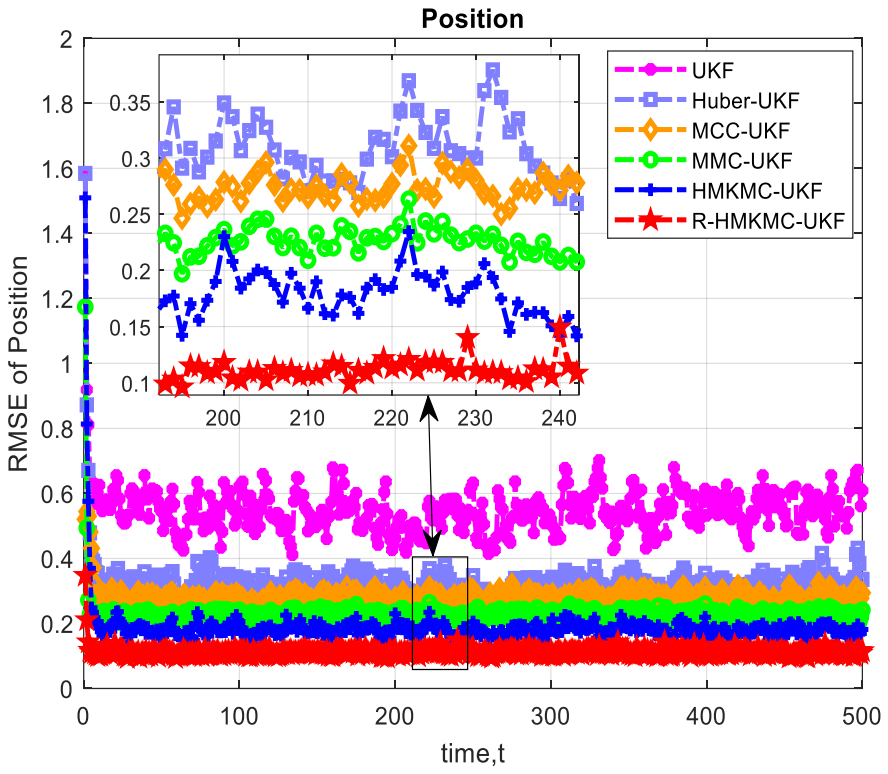

**Fig. 11.** RMSE of position estimate under scenario 3.

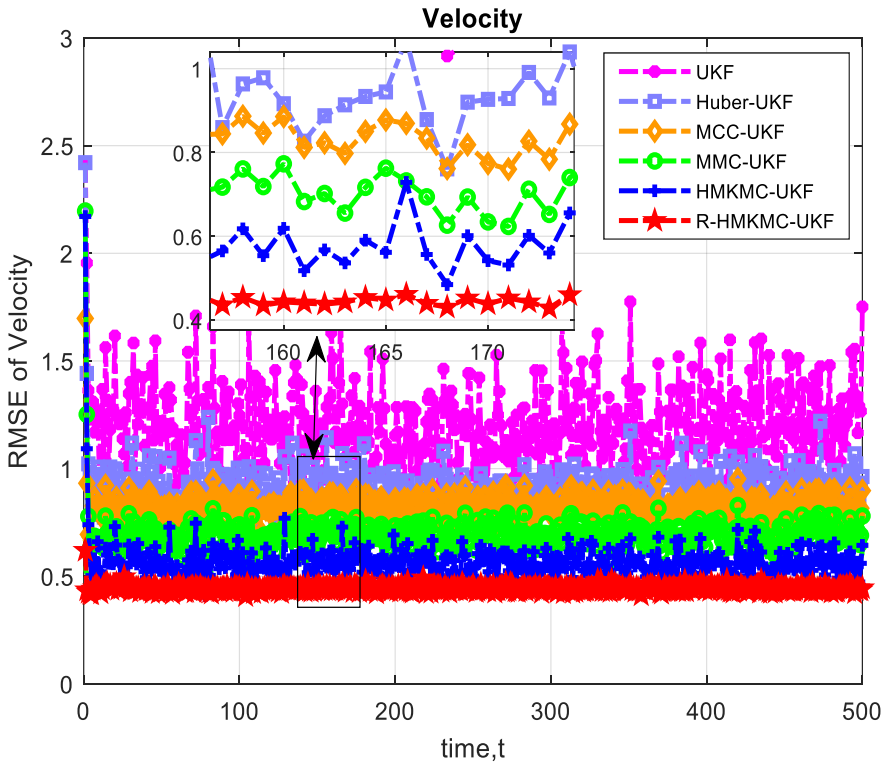

**Fig. 12.** RMSE of velocity estimate under scenario 3.

### *D. Investigating the sensitivity of kernel coefficients and verifying the convergence assumption.*

In the HMKMC-UKF algorithm, the bandwidth coefficients $\alpha$ and $\beta$ critically govern the trade-off between estimation accuracy and robustness under non-Gaussian noise and outliers. The Gaussian component ensures fast convergence and high precision under near-Gaussian conditions, but excessive $\alpha$ increases sensitivity to outliers. Conversely, the Versoria component, with its heavy-tailed, rational-form kernel, suppresses large errors without exponential computation, enhancing robustness, yet an overly dominant $\beta$ may slow convergence or degrade steady-state accuracy in benign noise.

More specifically, we investigate the impact of these two coefficients on estimation accuracy under simulation conditions identical to those in Scenario 1, with the results illustrated in Figures 13 and 14. Simulation results demonstrate that a balanced combination yields optimal performance under bimodal and asymmetric noise, outperforming single-kernel methods (e.g., MCC-UKF, MMC-UKF). Adaptive tuning of $\alpha$ and $\beta$ enables real-time adjustment to varying noise characteristics, ensuring sustained accuracy and stability. Thus, the synergistic interplay of and endows HMKMC-UKF with both rapid convergence and strong robustness, making it well-suited for state estimation in harsh, non-stationary environments.

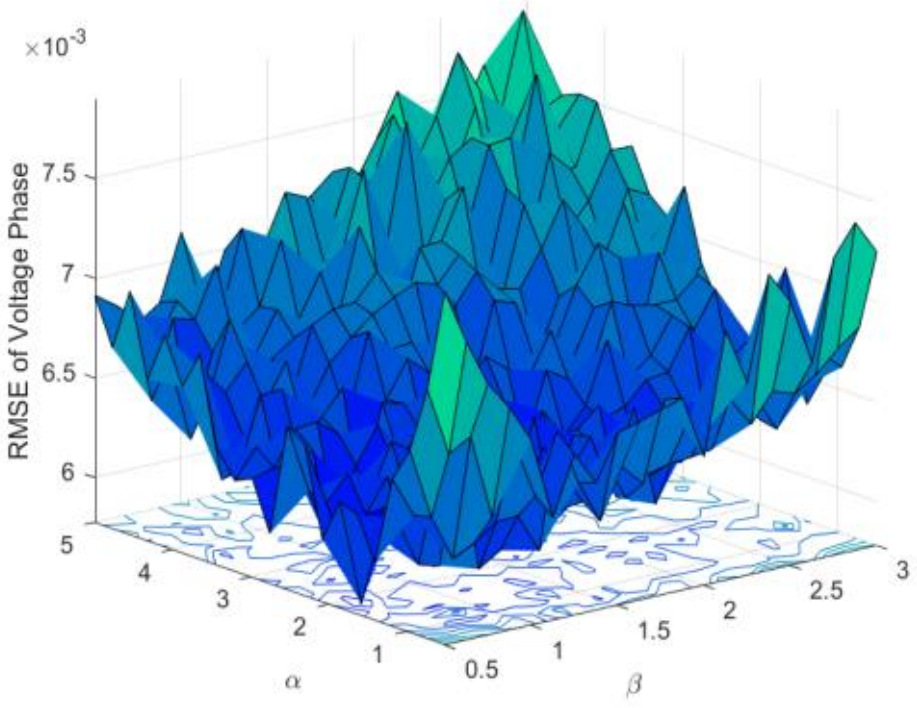

**Fig 13**. RMSE of the voltage phase under the coefficients $\alpha \in [0.5, 5.0]$ and $\beta \in [0.5, 3.0]$

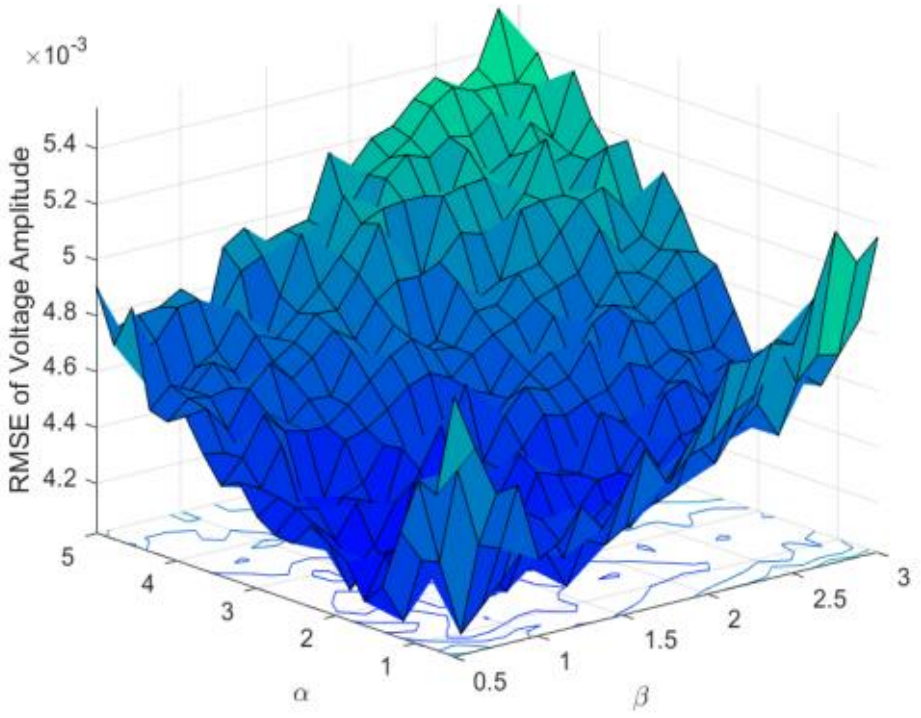

**Fig 14**. RMSE of the voltage amplitude under the coefficients $\alpha \in [0.5, 5.0]$ and $\beta \in [0.5, 3.0]$

In addition, the theoretical convergence properties of the proposed HMKMC-UKF algorithm are rigorously validated through comprehensive numerical experiments, which establish a direct and consistent link between analytical assumptions and empirical performance. As theoretically predicted, the fixed-point iteration underlying the state update exhibits numerical instability when the kernel bandwidth coefficients $\alpha$ and $\beta$ approach excessively small values, a phenomenon empirically confirmed by the emergence of a sharp divergence peak in Figures 15 and 16.

This region, explicitly labeled as the “Divergence Region” corresponds to an RMSE value exceeding those of adjacent stable zones. The abrupt and localized nature of this performance degradation provides unambiguous evidence of algorithmic breakdown under extreme parameter configurations, thereby empirically corroborating the theoretical condition that $\alpha$ and $\beta$ must exceed a certain threshold for guaranteed convergence. This experimental validation not only reinforces the theoretical framework but also offers practical guidance for coefficient selection, highlighting the critical importance of maintaining sufficient kernel bandwidth to ensure both stability and accuracy.

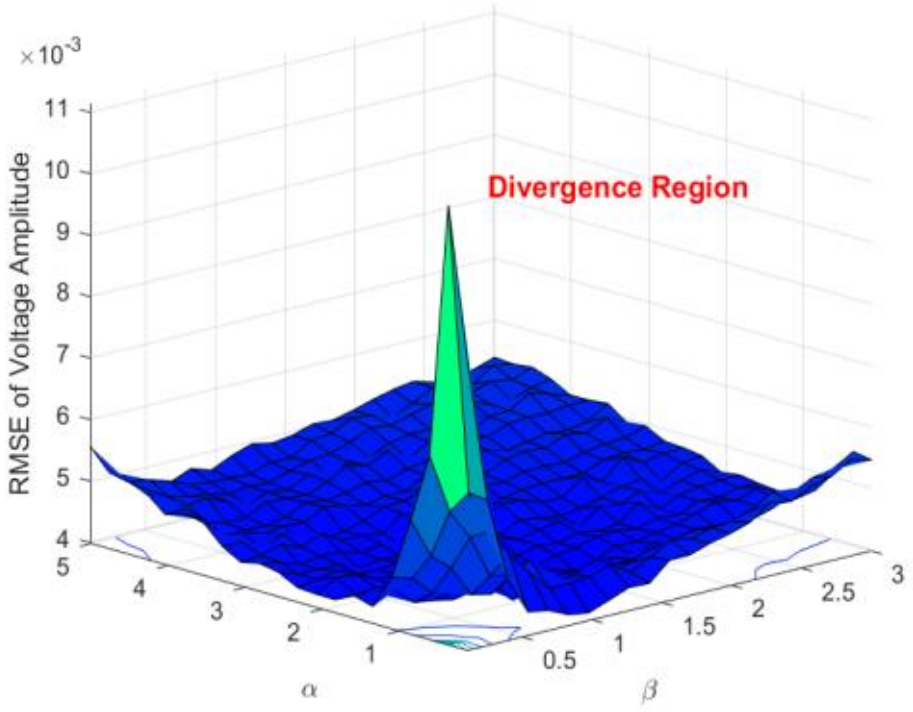

**Fig 15**. RMSE of the voltage amplitude under the coefficients $\alpha \in [0.1, 5.0]$ and $\beta \in [0.1, 3.0]$

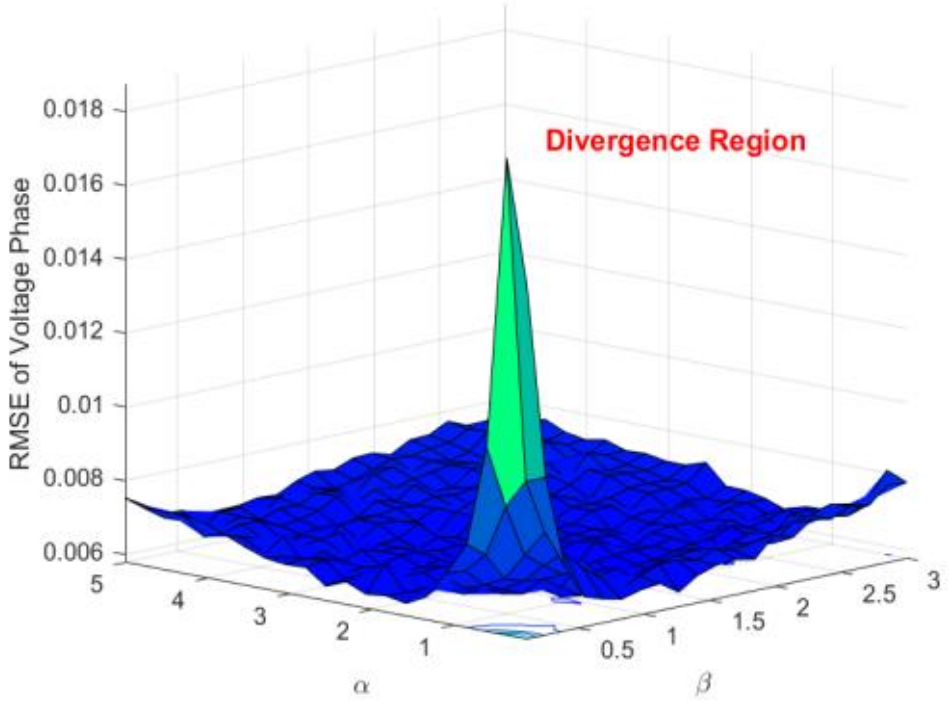

**Fig 16**. RMSE of the voltage phase under the coefficients $\alpha \in [0.1, 5.0]$ and $\beta \in [0.1, 3.0]$

## VII. CONCLUSION

In this paper, a novel HMKC criterion has been proposed that enhances the measurement of two random variables. Based on this, two filter algorithms, combined with UKF, are proposed: HMKMC-UKF and its robust version, R-HMKMC-UKF. In these proposed algorithms, the HMKMC criterion employs a mixture of two Gaussian-Versoria functions with flexible mean values as the kernel function. The EnPSO algorithm has been developed to address the selection of free coefficients, and numerical stability enhancement methods are applied. When facing non-Gaussian noise and outliers, they outperform existing algorithms. The state estimation results of the IEEE-30bus power system and land vehicle navigation under complex conditions have demonstrated accuracy and stability.

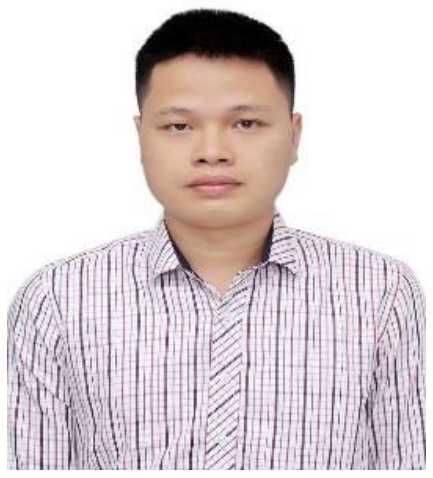

**Duc Viet Nguyen** received the Master’s degree in control engineering and automation from Le Quy Don University, Viet Nam, in 2019, and the Ph.D. degree in electrical engineering from Southwest Jiaotong University, Chengdu, China, in 2026. Since 2026, he has been a Postdoctoral Researcher with the School of Electrical Engineering, Southwest Jiaotong University, Chengdu, China.

His current research interests include automatic control systems, state estimation, and adaptive filtering algorithms.

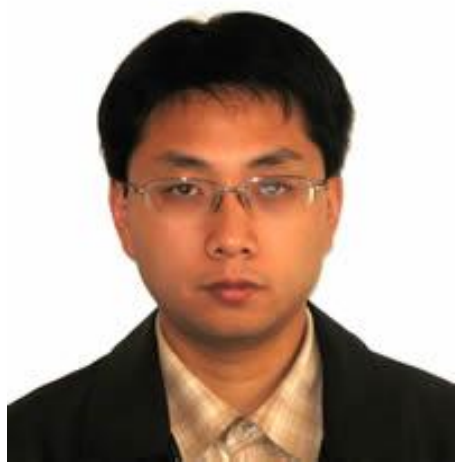

**Haiquan Zhao** (Senior Member, IEEE) received the B.S. degree in applied mathematics and the M.S. and Ph.D. degrees in signal and information processing from Southwest Jiaotong University, Chengdu, China, in 1998, 2005, and 2011, respectively.

Since 2012, he has been a Professor with the School of Electrical Engineering, Southwest Jiaotong University. From 2015 to 2016, he was a Visiting Scholar with the University of Florida, Gainesville, FL, USA. He is the author or coauthor of more than 280 international journal papers (SCI indexed) and owns 56 invention patents. His current research interests include information theoretical learning, adaptive filters, adaptive networks, active noise control, Kalman filters, machine learning, and artificial intelligence.

Dr. Zhao has won several provincial and ministerial awards and many best paper awards at international conferences or IEEE TRANSACTIONS. He has served as an Active Reviewer for several IEEE TRANSACTIONS, IET series, signal processing, and other international journals. He is currently a Handling Editor of Signal Processing, and also an Associate Editor for IEEE Transaction on Audio, Speech and Language Processing, IEEE TRANSACTIONS ON SYSTEMS, MAN AND CYBERNETICS: SYSTEM, IEEE SIGNAL PROCESSING LETTERS, IEEE SENSORS JOURNAL, and IEEE OPEN JOURNAL OF SIGNAL PROCESSING.

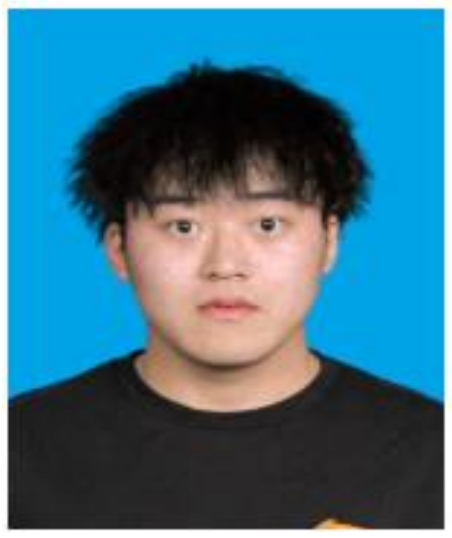

**Jinhui Hu** received the B.E. degree in electrical engineering and automation from Chang’ An University, Xi’an, China, in 2022. He is currently working toward the Ph.D degree in signal and information processing from the School of Electrical Engineering, Southwest Jiaotong University, Chengdu, China.

His current research interests include state estimation and adaptive filtering algorithms.